\documentclass[lettersize,journal]{IEEEtran}
\usepackage{amsmath,amssymb,booktabs,array,multirow,tabularx,url}
\usepackage{graphicx}
\usepackage{cite}
\usepackage{algorithm}
\usepackage{algpseudocode}

\allowdisplaybreaks[1]
\usepackage{xr-hyper}
\usepackage[hidelinks]{hyperref}
\hypersetup{pdftitle={An Evolutionary Computation Approach to Field-Calibrated N-Player Trust Games for Counterfactual Analysis},pdfauthor={Ruqiang Guo and Linjie Liu}}
\graphicspath{{figures/}}
\newcommand{\E}{\mathbb E}

\newcommand{\ind}{\mathbf1}
\newcommand{\PAR}{Parameters: $Z=100$, $\alpha=0.182$, $N=4,5,6$ (220, 369 and 975 groups), $t_0=1$, $b=1.12$, $\beta=10$ and $\mu=0.01$}

\begin{document}

\title{An Evolutionary Computation Approach to Field-Calibrated $N$-Player Trust Games for Counterfactual Analysis}

\author{Ruqiang Guo, Shijia Hua, Shouxiang Zhao, Liang Zhang and Linjie Liu
\thanks{Ruqiang Guo and Shouxiang Zhao are with the College of Mathematics and Computer, Guilin Normal College, Guilin, Guangxi 541000, China.}%
\thanks{Shijia Hua, Liang Zhang, Linjie Liu are with the College of Science, Northwest A\&F University, Yangling, Shaanxi 712100, China (corresponding author, e-mail: linjieliu1992@nwafu.edu.cn).}}

%\markboth{IEEE Transactions on Evolutionary Computation}%
%{Guo and Liu: A Field-Calibrated $N$-Player Trust Game for Counterfactual Analysis of Group Lending}

\maketitle

\begin{abstract}
Understanding the coevolutionary dynamics of trust and reciprocity in group lending is crucial, especially when loan renewal requires full repayment by the group. In this paper, we model the system as an $N$-player evolutionary trust game within a finite population, where borrowers act as boundedly rational evolutionary agents adapting their strategies over time. We perform an evolutionary parameter calibration using field data from 1589 borrowing groups in Sierra Leone, targeting the mean on-time repayment rate of 90.4\% in later loan cycles. Our coevolutionary model reveals a counterintuitive dynamic: it predicts higher repayment in larger groups, whereas field data shows the opposite. Through counterfactual evolutionary experiments, we show that at a gross interest rate of 1.12, a 15\% reduction in renewal value drastically lowers the lending share of banks from 64–92\% to 10–48\% across five calibrated parameter sets. Furthermore, simulating evolutionary strategy updates with different co-repayment rules reveals that using up to one-quarter of trustworthy borrowers’ business surplus for co-repayment can accelerate the evolutionary convergence toward high-trust states (from 99.0\% to 99.2–99.8\%). Interestingly, full co-repayment yields the lowest long-run repayment but the fastest evolutionary recovery from low-trust traps across all calibrated sets. 
\end{abstract}

\begin{IEEEkeywords}
Coevolutionary algorithms, evolutionary game theory, finite-population dynamics, $N$-player trust game, evolutionary parameter calibration, group lending.
\end{IEEEkeywords}

\section{Introduction}\label{sec:intro}
\IEEEPARstart{G}{roup} lending is a widely used form of microcredit for borrowers who lack collateral \cite{morduch1999}. It relies on two rules \cite{besley1995,ghatak1999}: under joint liability, members are jointly responsible for the group's repayment, and under contingent renewal, the group can borrow again only after full repayment. Neither rule necessarily improves repayment. Joint liability encourages members who can repay to pay for others but can also lead to joint default \cite{besley1995}, and partial joint liability may outperform full joint liability \cite{allen2016}. Contingent renewal gives a dynamic incentive to repay \cite{morduch1999,egli2004} but may cause borrower runs, in which borrowers default because they expect others to default \cite{bondrai2009}. In 1589 borrowing groups in Sierra Leone, on-time repayment falls from 97.9\% in the first loan cycle to about 90\% in the fourth and fifth \cite{sabin2026}.

Evolutionary game theory describes how repayment behavior can change as individuals imitate strategies with higher payoffs \cite{szabo1998,nowak2004}. The $N$-player trust game (NTG) extends the trust game \cite{berg1995} to groups: investors divide their funds among trustees, and only trustworthy trustees return part of the proceeds. Using replicator dynamics in an infinite well-mixed population, Abbass et al.\ found that trust collapses when untrustworthy trustees are present \cite{abbass2016}. Later studies added networks \cite{chica2018,hu2021,zhu2025b,liu2026b}, reinforcement learning \cite{guo2026} and incentives \cite{guo2024,liu2025}. In addition, some studies also focus on hierarchical models, which divide investors and trustees into subgroups that only imitate within their roles \cite{sun2022,guo2023,lim2024,zhou2024,zhou2025}, and the two participants and platform models also separate roles \cite{chiong2022,wang2025twoplayer,zhang2026cp,zhou2026,chibaokabe2026}. These work most use replicator dynamics or network simulations. The NTG has also been studied in finite populations \cite{greenwood2016}, where later work analyzes the resulting Markov chain through its stationary distribution and gradient of selection \cite{liu2022,liu2024,liu2025}.

\begin{figure*}[!t]
\centering
\includegraphics[width=\textwidth]{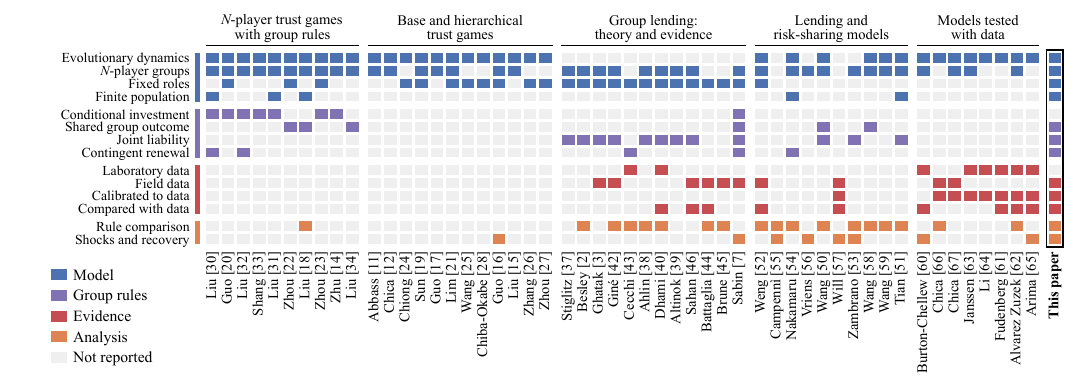}
\caption{Related work and contribution. The studies compared here leave three gaps: (1) among the evolutionary studies, two include joint liability and three include contingent renewal, but none includes both; (2) none of the 12 theoretical and empirical studies of group lending includes evolutionary dynamics; (3) none of the 22 trust game studies uses data, and only two evolutionary studies set their parameters using field data, neither of which addresses lending. Each column represents a study, grouped by research area and ordered by year; the last column is this paper. Studies are labeled by first author and reference number. Each row represents a feature. Colored cells mark reported features, and gray cells mark features not reported. Conditional investment means that investors invest according to the number of trustworthy trustees in the group. Shared group outcome refers to group-level reputation, rewards, punishment or renewal. Contingent renewal means that subsequent loans or interactions depend on repayment or trustworthiness.}\label{fig:lit}
\end{figure*}

The NTG resembles group lending, with lending banks as investors and borrowers as trustees. In some NTG models, a trustee's payoff depends on the other trustees: investors invest according to the number or share of trustworthy trustees \cite{liu2022,liu2023,liu2024,shang2023,zhu2025b} or only in trustworthy ones \cite{guo2023}, and trustees share a reputation \cite{zhou2024}, rewards or fines \cite{liu2025}, or punishment \cite{liu2026} as a group. Conditional investment in repeated games resembles contingent renewal, since investors continue only if the group is sufficiently trustworthy \cite{liu2022,liu2023}. None of these models, however, lets trustees repay for others or gives renewal value to the whole group after full repayment. In group lending, both rules make a borrower's payoff depend on the number of trustworthy borrowers in its group, so a borrower can be pivotal, as in threshold public goods and $N$-person stag hunt games \cite{pacheco2009,santos2011} and in the threshold dilemma described by Sabin et al.\ \cite{sabin2026}. In our model, pivotality arises from co-repayment and threshold renewal, and the lending share of banks determines how often borrowers are funded and what being pivotal is worth.

Group lending theory explains how joint liability replaces collateral through peer monitoring, social sanctions and the formation of groups by type \cite{stiglitz1990,besley1995,ghatak1999}, and recent work examines common shocks, risk-sharing groups, and guilt and shame under joint liability \cite{ahlin2022,altinok2023,dhami2022}. Empirical studies test lending rules with randomized controlled trials (RCTs), other field and lab-in-the-field experiments, and administrative data \cite{banerjee2015,gine2014,cecchi2021,battaglia2023,brune2025,sahan2022}. RCTs directly identify causal effects but are costly and test few rules; when trials are difficult, calibrated and structural models allow counterfactual experiments \cite{kydland1996,low2017,kaboski2011}. These studies mainly analyze equilibria among given borrowers or compare a few contracts, not how repayment behavior evolves in a population.

Evolutionary and agent-based models describe both long-run states and transitions after rule changes. They have examined joint liability with punishment \cite{wang2022}, static and dynamic joint liability \cite{tian2026}, peer-to-peer lending guarantees \cite{weng2021}, and savings, mutual aid, transfer, insurance and risk-sharing arrangements \cite{zambrano2022,nakamaru2022a,campenni2022,vriens2022,will2023,wang2025index,wang2025risk}, but none combines joint liability with contingent renewal, and only one is calibrated to field data \cite{will2023}. Evolutionary and learning models tested with data mostly use laboratory data \cite{burtonchellew2021,fudenberg2024,alvarezzuzek2025,janssen2022,li2023psy,arima2026} and rarely field data \cite{chica2021,chica2022}, and none of these addresses lending. NTG studies mainly use illustrative parameter values.

Fig.~\ref{fig:lit} compares these studies across 14 features and shows the three gaps they leave: none of the evolutionary studies includes both joint liability and contingent renewal, none of the group lending studies includes evolutionary dynamics, and none of the trust game studies uses field data on lending. We therefore build a finite-population hierarchical NTG with co-repayment and threshold renewal, distinguish three cases from the payoff field without mutation, and compute the stationary distribution and gradient of selection. We calibrate the model to field data from Sierra Leone, check two features of the data not used in calibration, and change one rule at a time, such as the renewal value, co-repayment ratio or renewal threshold, to compare long-run repayment, lending and recovery. We ask: (i) Which long-run state is consistent with the field repayment level? (ii) How does lending change when renewal value falls? (iii) How does co-repayment affect long-run repayment and recovery from low trust? Because the finite-population Markov chain is solved exactly rather than simulated, the NTG, first studied in \cite{abbass2016}, can be calibrated on parameter grids and used to compare many rule variants. We find that the field repayment level places all calibrated parameter sets near the boundary between partial and full lending, where banks are close to break-even and lending contracts sharply when renewal value falls, and that co-repayment trades long-run repayment against recovery speed, with one-quarter co-repayment improving on no co-repayment in both.

%=====================================================================
\section{Model and Methods}\label{sec:model}
\subsection{Hierarchical NTG With Co-Repayment and Threshold Renewal}
Consider a finite, well-mixed population of $Z$ individuals: $Z_I=\lfloor\alpha Z\rceil$ investors (banks) and $Z_T=Z-Z_I$ trustees (borrowers), where $\lfloor\cdot\rceil$ rounds to the nearest integer, $0<\alpha<1$, and both counts are at least 2. Banks lend ($I$) or do not lend ($O$). Borrowers are trustworthy ($T$) and repay according to the contract, or untrustworthy ($U$) and choose not to repay although they can (strategic default). In each game, $N$ individuals are drawn at random to form a group with $k_I,k_O,k_T,k_U$ individuals using each strategy ($k_I+k_O+k_T+k_U=N$). Following group lending practice, we assume:

(1) The population is hierarchical: banks and borrowers cannot change roles and learn only from their own subpopulation.

(2) Each lending bank invests $t_0$, and the total $k_It_0$ is divided equally among the $k_T+k_U$ borrowers, each of whom obtains a business return equal to the return multiplier $R$ times the funds received \cite{abbass2016}. Unlike the classical NTG, in which untrustworthy trustees have a higher return multiplier \cite{abbass2016}, both borrower types have the same $R$; untrustworthy borrowers gain by not repaying. The gross interest rate $b$ ($1<b<R$) is the amount due per unit of funds, so the group owes $bk_It_0$.

(3) Co-repayment: trustworthy borrowers repay their own shares and use their business surplus to repay for untrustworthy borrowers, who repay nothing. The group repays in full if and only if $k_TR\geq(k_T+k_U)b$; trustworthy borrowers then share the amount due equally, and otherwise they repay their entire business returns.

(4) Threshold renewal: if the group repays in full, every borrower, untrustworthy ones included, receives a renewal value $V$; otherwise, no one does.

(5) A group without a lending bank ($k_I=0$) or without a borrower is not funded, and all payoffs are zero.

\begin{figure}[!tbp]
\centering
\includegraphics[width=\columnwidth,trim=20 12 11 25,clip]{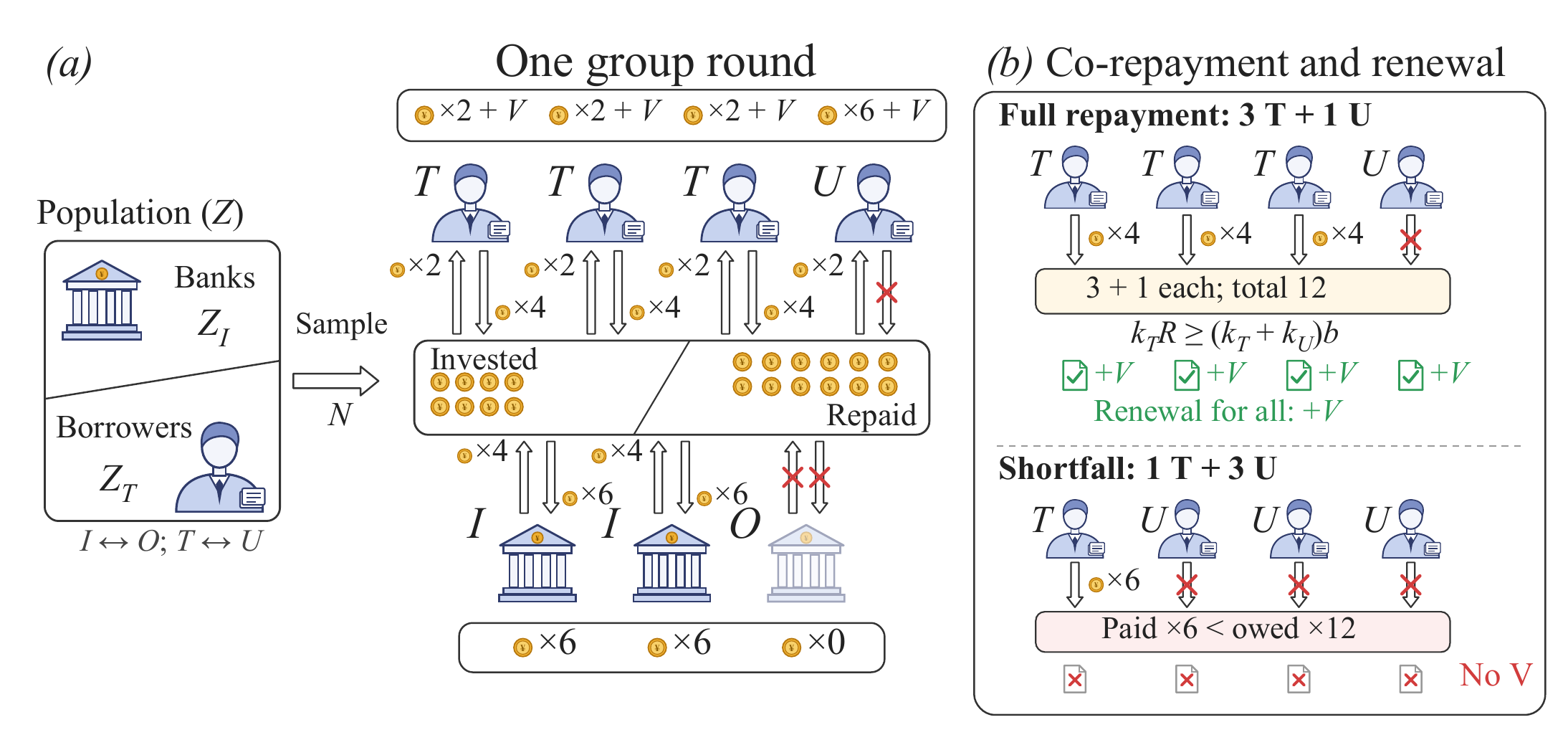}
\caption{Brief schematic diagram of the model. Under co-repayment and threshold renewal, trustworthy borrowers repay on behalf of untrustworthy borrowers, and the group receives renewal only after full repayment. \textit{(a)} The population contains $Z_I$ banks (investors) and $Z_T$ borrowers (trustees), who imitate only within their own roles. Group members are sampled without replacement. The example group has two lending banks and four borrowers, with $R=3$ and $b=1.5$; coin counts give the amounts invested, received, repaid and kept. \textit{(b)} The entire group receives renewal if the combined business return of trustworthy borrowers covers the amount due. Otherwise, trustworthy borrowers give up their entire business returns, and the group receives no renewal.}\label{fig:schematic}
\end{figure}

In a funded group, each borrower receives $k_It_0/(k_T+k_U)$ and obtains $k_It_0R/(k_T+k_U)$, and the group repayment rate is $\min\{1,k_TR/[(k_T+k_U)b]\}$. Each lending bank receives a fraction $1/k_I$ of the amount repaid, so it earns $(b-1)t_0$ with full repayment and $k_TRt_0/(k_T+k_U)-t_0$ otherwise; it gains when the group repayment rate exceeds $1/b$ and loses when it is below. With full repayment, a trustworthy borrower pays $bk_It_0/k_T$ and receives $V$; with partial repayment, it gives up its business return and receives no renewal. An untrustworthy borrower keeps its business return and receives $V$ if the group repays in full. The combined payoff of all members is $(R-1)k_It_0+(k_T+k_U)V$ with full repayment and $(R-1)k_It_0$ otherwise, that is, the net business return plus the renewal value received. Fig.~\ref{fig:schematic} illustrates the game.

By assumption (3), full repayment requires $\lceil (k_T+k_U)b/R\rceil$ trustworthy borrowers, so it is impossible when $R<b$, and a higher $R$ reduces the number needed. The baseline values are $Z=100$, $t_0=1$, $\omega=1$, $\beta=10$ and $\mu=0.01$, as in \cite{liu2024,liu2025}; the group sizes, $\alpha$, $b$, $R$ and $V$ are set in Section~\ref{sec:calib}, and Table~S1 in Section~S1 lists all parameters.

Let $N_I,N_O,N_T,N_U$ be the numbers using each strategy among the other $N-1$ members of a focal individual's group. A focal lending bank's group has $N_T+N_U$ borrowers and $N_I+1$ lending banks; a focal borrower's group has $N_T+N_U+1$ borrowers, of whom $N_T+1$ are trustworthy if the focal borrower is trustworthy and $N_T$ otherwise. The payoffs of a lending bank, a bank that does not lend, a trustworthy borrower and an untrustworthy borrower are
\begin{align}
\pi_I&=\begin{cases}0,& N_T+N_U=0,\\[4pt] t_0\left[\min\left\{b,\ \dfrac{N_TR}{N_T+N_U}\right\}-1\right],&\text{otherwise};\end{cases}\label{eq:piI}\\
\pi_O&=0;\label{eq:piO}\\
\pi_T&=\begin{cases}\dfrac{N_It_0R}{N_T+N_U+1}-\dfrac{N_It_0b}{N_T+1}+V,& \begin{gathered}N_I\geq1\ \text{and}\\(N_T+1)R\geq\\(N_T+N_U+1)b,\end{gathered}\\[8pt]0,&\text{otherwise};\end{cases}\label{eq:piT}\\
\pi_U&=\begin{cases}0,& N_I=0,\\[4pt] \begin{aligned}&\dfrac{N_It_0R}{N_T+N_U+1}\\&\quad+V\ind\big[N_TR\geq(N_T+N_U+1)b\big]\end{aligned},&\text{otherwise}.\end{cases}\label{eq:piU}
\end{align}
For $N_I\geq1$, the payoff gap between the two borrower types has three forms:
\begin{equation}
\pi_T-\pi_U=\begin{cases}
-\dfrac{N_It_0R}{N_T+N_U+1}, & \begin{aligned}&(N_T+1)R\\&\quad<(N_T+N_U+1)b,\end{aligned}\\[8pt]
V-\dfrac{N_It_0b}{N_T+1}, & \begin{aligned}&N_TR<(N_T+N_U+1)b\\&\quad\leq(N_T+1)R,\end{aligned}\\[8pt]
-\dfrac{N_It_0b}{N_T+1}, & N_TR\geq(N_T+N_U+1)b.
\end{cases}
\label{eq:gap_given}
\end{equation}
The group fails to repay in full in the first form even if the focal borrower is trustworthy, and repays in full in the third form whatever it does. Only in the second form is the focal borrower pivotal, its choice deciding full repayment, and only then can a trustworthy borrower earn more than an untrustworthy one.

\subsection{Expected Payoffs in a Finite Population}
Let $i_I$ and $i_T$ be the numbers of lending banks and trustworthy borrowers, so that $i_O=Z_I-i_I$ and $i_U=Z_T-i_T$. The population state is $s=(i_I,i_T)$, with lending share $i_I/Z_I$ and trustworthy share $i_T/Z_T$. The focal individual's $N-1$ co-players are sampled without replacement from the other $Z-1$ individuals, so their composition follows a multivariate hypergeometric distribution \cite{liu2022}. Averaging over it gives the expected payoff $f_X(s)$ of strategy $X\in\{I,O,T,U\}$.

The expected payoff of a trustworthy borrower is
\begin{equation}
f_T(s)=\sum_{\substack{N_I+N_O+N_T\\+N_U=N-1}}\frac{\binom{i_I}{N_I}\binom{Z_I-i_I}{N_O}\binom{i_T-1}{N_T}\binom{Z_T-i_T}{N_U}}{\binom{Z-1}{N-1}}\,\pi_T,
\label{eq:fT}
\end{equation}
and that of an untrustworthy borrower is
\begin{equation}
f_U(s)=\sum_{\substack{N_I+N_O+N_T\\+N_U=N-1}}\frac{\binom{i_I}{N_I}\binom{Z_I-i_I}{N_O}\binom{i_T}{N_T}\binom{Z_T-i_T-1}{N_U}}{\binom{Z-1}{N-1}}\,\pi_U.
\label{eq:fU}
\end{equation}
In the baseline model, a lending bank's payoff depends only on the number of borrowers $n=N_T+N_U$ and trustworthy borrowers $N_T$ in its group (Eq.~\eqref{eq:piI}); its expected payoff $f_I(s)$ is independent of $i_I$ when at least one bank lends and nondecreasing in $i_T$, strictly for the group sizes used here, and $f_O(s)=0$. The formula for $f_I(s)$, the convention for absent strategies and the averaging over observed group sizes are given in Section~S1.

Unlike multinomial sampling in an infinite population, Eqs.~\eqref{eq:fT} and \eqref{eq:fU} exclude the focal individual. When both borrower types are present, the expected payoff gap is
\begin{equation}
f_T(s)-f_U(s)=\E_T[\pi_T-\pi_U]+\big(\E_T[\pi_U]-\E_U[\pi_U]\big),
\label{eq:split}
\end{equation}
where $\E_T$ and $\E_U$ average over co-player compositions after excluding a trustworthy or an untrustworthy focal borrower, respectively. The first term averages Eq.~\eqref{eq:gap_given} under the same co-player distribution for both strategies. The second accounts for the difference between the two sampling pools. The pool for $\E_T$ contains one fewer trustworthy and one more untrustworthy borrower than the pool for $\E_U$. This substitution leaves the business-return component of $\pi_U$ unchanged and can only reduce its renewal component, making the correction nonpositive for $V\geq0$. The differing borrower is sampled with probability $(N-1)/(Z-1)$ and can change $\pi_U$ by at most $V$. Thus, the correction has magnitude at most $V(N-1)/(Z-1)$ and is $O(1/Z)$ for fixed $N$ and $V$.

\subsection{Markov Process}\label{sec:markov}
We describe strategy evolution as a Markov process \cite{nowak2006,liu2024,liu2025}. With $Z_I$ and $Z_T$ fixed, the state $s$ determines the strategy composition, and the state space $\mathcal S=\{0,\ldots,Z_I\}\times\{0,\ldots,Z_T\}$ has $(Z_I+1)(Z_T+1)$ states, 1577 for the baseline population of 18 banks and 82 borrowers. With fixed parameters and rules, expected payoffs and transition probabilities depend only on the current state.

At each step, a randomly selected individual compares itself with another individual of the same role and, with probability $1-\mu$, adopts that individual's strategy with the Fermi probability \cite{szabo1998}
\begin{equation}
P(X\leftarrow Y\mid s)=\frac{1}{1+\exp[-\beta(f_Y(s)-f_X(s))]}
\end{equation}
where $X$ and $Y$ are the strategies of the selected and the compared individual and $\beta$ is the intensity of selection; with probability $\mu$, the selected individual instead mutates to the other strategy of its role. A change from strategy $X$ to $Y$ within a role therefore has probability
\begin{equation}
\begin{split}
T_{X\to Y}(s)&=(1-\mu)\frac{i_X}{Z}\cdot\frac{i_Y}{Z_r-1}\\
&\quad\cdot\frac{1}{1+\exp[-\beta(f_Y(s)-f_X(s))]}+\mu\frac{i_X}{Z},
\end{split}
\label{eq:TXY}
\end{equation}
where $i_X$ and $i_Y$ are the strategy counts in state $s$ and the role size $Z_r$ is $Z_I$ for banks and $Z_T$ for borrowers. The transition probabilities between neighboring states are
\begin{equation}
\begin{aligned}
T_{s\to s+(1,0)}&=T_{O\to I}(s), & T_{s\to s-(1,0)}&=T_{I\to O}(s),\\
T_{s\to s+(0,1)}&=T_{U\to T}(s), & T_{s\to s-(0,1)}&=T_{T\to U}(s).
\end{aligned}
\label{eq:nbr}
\end{equation}
All other transitions have zero probability, and $T_{s\to s}$ is the remainder. These probabilities define the transition matrix $P$. For $\mu>0$, the chain is irreducible and has a unique stationary distribution $\bar p=(\bar p_s)$,
\begin{equation}
\bar pP=\bar p,\qquad \sum_s\bar p_s=1,
\label{eq:stat}
\end{equation}
which gives the long-run fraction of time spent in each state. For $0<\mu<1$, every state can also remain unchanged, so the chain is aperiodic and the state distribution converges to $\bar p$ from any initial state.

The gradient of selection gives the expected change in strategy counts at each update \cite{santos2011,liu2025}:
\begin{equation}
\begin{split}
\nabla(s)&=\big(T_{U\to T}(s)-T_{T\to U}(s)\big)\mathbf u_T\\
&\quad+\big(T_{O\to I}(s)-T_{I\to O}(s)\big)\mathbf u_I,
\end{split}
\label{eq:grad}
\end{equation}
where $\mathbf u_I=(1,0)^{\mathrm T}$ and $\mathbf u_T=(0,1)^{\mathrm T}$. From Eq.~\eqref{eq:TXY}, the component in the trustworthy direction is
\begin{equation}
\begin{aligned}
&T_{U\to T}(s)-T_{T\to U}(s)\\
&\quad=(1-\mu)\frac{i_T(Z_T-i_T)}{Z(Z_T-1)}\tanh\frac{\beta(f_T(s)-f_U(s))}{2}\\
&\qquad+\mu\frac{Z_T-2i_T}{Z}.
\end{aligned}
\label{eq:gradT}
\end{equation}
The lending component has the same form, with $\beta f_I(s)/2$ as the argument of $\tanh$ \cite{pacheco2009}. Without the mutation term, with $\beta>0$ and both strategies of a role present, trustworthy borrowers therefore increase when $f_T(s)-f_U(s)>0$, and lending banks increase when $f_I(s)>0$.

Averaging over the stationary distribution gives the average strategy frequencies
\begin{equation}
\begin{aligned}
\bar\rho_I&=\sum_{s\in\mathcal S}\bar p_s\frac{i_I}{Z_I}, & \bar\rho_O&=1-\bar\rho_I,\\
\bar\rho_T&=\sum_{s\in\mathcal S}\bar p_s\frac{i_T}{Z_T}, & \bar\rho_U&=1-\bar\rho_T,
\end{aligned}
\label{eq:rho}
\end{equation}
and the average payoffs $\bar f_X=\sum_s\bar p_sf_X(s)$, $X\in\{I,T,U\}$, with $\bar f_O=0$ \cite{liu2024,liu2025}; states in which $X$ is absent contribute zero (Section~S1). The long-run repayment rate is the repayment rate of funded groups weighted by the amount due:
\begin{equation}
\text{Long-run repayment rate}=\frac{\sum_s\bar p_s\E_s[\text{amount repaid}]}{\sum_s\bar p_s\E_s[\text{amount due}]},
\label{eq:lrr}
\end{equation}
where $\E_s$ averages over randomly formed groups in state $s$; the field rate, by contrast, weights groups equally within each loan cycle (Section~\ref{sec:calib}). Random grouping leaves some groups without a lending bank: under the baseline parameters, 37\% of groups are unfunded in the long run. Algorithm~\ref{alg:chain} computes the stationary distribution $\bar p$ and the associated long-run outcomes exactly, without sampling trajectories.

Iterating $p_{t+1}=p_tP$ from a given initial state gives the exact expected path. One generation consists of $Z$ steps, so each individual has one update opportunity on average. Recovery time is the earliest generation from which the expected lending share stays less than 0.05 from its stationary mean; for recovery from a specified state, the expected trustworthy share must also stay less than 0.03 from its stationary mean. For a common shock or renewal suspension, time is counted from its onset and the check begins when it ends. Each rule has its own stationary means. The low-trust initial state has a lending share of 0.95 and a trustworthy share of 0.2. Table~S9 also reports recovery from a lending share of 0.05 and a trustworthy share of 0.1. A single stochastic realization may recover faster or slower than the expected path.

\begin{algorithm}[!t]
\caption{Long-run outcomes of the hierarchical NTG in a finite population}\label{alg:chain}
\begin{algorithmic}[1]
\Require $Z$, $\alpha$, numbers of groups of each size $N$, $t_0$, $b$, $R$, renewal value $V$ or $V(s)$ (Section~S4), rule variant, $\beta$, $\mu$
\Ensure $P$, $\bar p$, $\nabla(s)$, $\bar\rho_I$, $\bar\rho_T$, $\bar f_X$, long-run repayment rate
\Function{Payoffs}{$v$} \Comment{Renewal value $v$}
\For{each group composition $(k_I,k_T,k_U)$ with $k_I+k_T+k_U\leq\max N$}
\State Store $\pi_I$, $\pi_T$, $\pi_U$ at $V=v$ (Eqs.~\eqref{eq:piI}--\eqref{eq:piU} or the rule variant)
\EndFor
\ForAll{$s\in\mathcal S$ and group sizes $N$}
\State Compute $f_X^N(s)$, $X\in\{I,T,U\}$, by Eqs.~\eqref{eq:fT}, \eqref{eq:fU} and (S1.2); $f_O^N(s)\gets0$
\EndFor
\State $f_X(s)\gets\sum_Nw_Nf_X^N(s)$, with $w_N$ proportional to $N$ times the number of groups of size $N$
\State \Return $f_X(s)$ for all $s\in\mathcal S$ and $X\in\{I,O,T,U\}$
\EndFunction
\Statex
\State $Z_I\gets\lfloor\alpha Z\rceil$, $Z_T\gets Z-Z_I$; enumerate $\mathcal S$
\If{$V$ does not depend on $s$}
\State $f\gets$ \Call{Payoffs}{$V$}
\Else \Comment{Payoffs are linear in $V$}
\State $f^{(0)}\gets$ \Call{Payoffs}{$0$}, $f^{(1)}\gets$ \Call{Payoffs}{$1$}
\State $f_X(s)\gets f_X^{(0)}(s)+V(s)\,[f_X^{(1)}(s)-f_X^{(0)}(s)]$
\EndIf
\ForAll{$s\in\mathcal S$}
\State Compute $T_{O\to I}(s)$, $T_{I\to O}(s)$, $T_{U\to T}(s)$, $T_{T\to U}(s)$ by Eq.~\eqref{eq:TXY} and $\nabla(s)$ by Eq.~\eqref{eq:grad}
\State Compute $\E_s[\text{amount repaid}]$ and $\E_s[\text{amount due}]$ over randomly formed groups, weighting each size $N$ by its number of groups
\EndFor
\State Assemble the sparse matrix $P$ by Eq.~\eqref{eq:nbr}, with $T_{s\to s}$ as the remainder
\State Solve Eq.~\eqref{eq:stat} for $\bar p$
\State Compute $\bar\rho_I$, $\bar\rho_T$ by Eq.~\eqref{eq:rho}, $\bar f_X\gets\sum_s\bar p_sf_X(s)$, and the long-run repayment rate by Eq.~\eqref{eq:lrr}
\end{algorithmic}
\end{algorithm}

\subsection{Rule Variants in the Counterfactuals}
Each counterfactual changes one rule or parameter and keeps the sampling and update rules. The co-repayment ratio $\omega\in[0,1]$ is the fraction of business surplus a trustworthy borrower uses for co-repayment, so it pays at most $c=\min(R,b)+\omega\max(R-b,0)$ per unit of funds and full repayment requires $k_Tc\geq(k_T+k_U)b$; $\omega=1$ is the baseline and $\omega=0$ means no co-repayment (payoffs in Section~S1).

Renewal rules have three variants. A relaxed threshold $\theta<1$ allows renewal when the group repayment rate is at least $\theta=0.9$, 0.8, 0.7, 0.6 or 0.5. Under individual liability with individual renewal, a trustworthy borrower repays only its own share and receives $V$ if it repays this share in full; if $R<b$, it repays its entire business return and receives no renewal. An untrustworthy borrower neither repays nor receives renewal (Section~S1). A quota rule keeps co-repayment but replaces renewal value with additional lending: each lending bank invests $t_0+\kappa k_T/[k_I(k_T+k_U)]$, where $\kappa$ is the loan increase.

Contract and environmental variants change $b$, $V$, $R$ or $\alpha$. A common shock lowers $R$, and a renewal suspension sets $V$ to zero, for a fixed period, after which the parameters return to their original values.

%=====================================================================
\section{Evolutionary Dynamics}\label{sec:dyn}
We analyze the payoff field (Eq.~\eqref{eq:gradT} without mutation) at $R=3$ and the baseline renewal value $V=2.35$ calibrated in Section~\ref{sec:calib}, with the other parameters in Table~S1. Section~S3 gives further parameter combinations.

\subsection{Payoff Structure and the Three Cases}\label{sec:cases}
\begin{figure*}[!t]
\centering
\includegraphics[width=\textwidth]{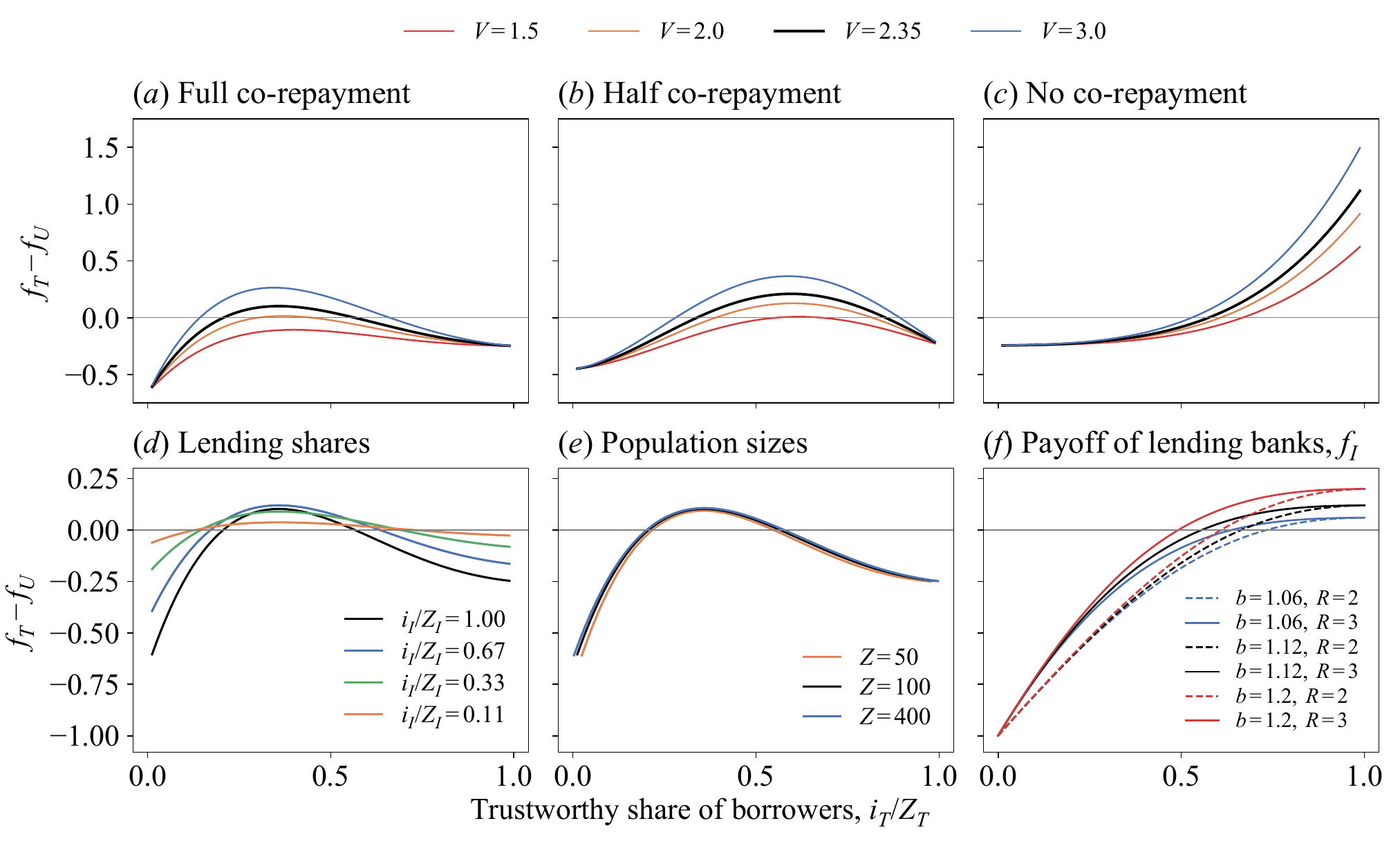}
\caption{With co-repayment, the borrower payoff gap first increases and then decreases with the trustworthy share; without co-repayment, it increases monotonically. \textit{(a)--(c)} Payoff gap $f_T-f_U$ at different renewal values $V$ under full lending, for $\omega=1$, 0.5, and 0, respectively, with a common legend at the top. \textit{(d)} Different lending shares, with $\omega=1$ and $V=2.35$. \textit{(e)} Different population sizes $Z$, with full lending, $\omega=1$, and $V=2.35$. \textit{(f)} Expected payoff $f_I$ of a lending bank at different $b$ and $R$. Panels in each row have the same vertical range. The vertical axes in \textit{(a)--(e)} show $f_T-f_U$; the axis in \textit{(f)} shows $f_I$. Other parameters are $Z=100$, $R=3$, $V=2.35$, $b=1.12$, $\alpha=0.182$, $N=4,5,6$ with 220, 369, and 975 groups, respectively, and $t_0=1$.}\label{fig:payoff}
\end{figure*}

With full lending and full co-repayment, the payoff gap $f_T-f_U$ between trustworthy and untrustworthy borrowers first increases and then decreases with the trustworthy share: at low shares most groups fail even with a trustworthy focal borrower, and at high shares one untrustworthy borrower rarely prevents full repayment. Renewal value favors trustworthy borrowers most where a borrower is most likely to be pivotal (Fig.~\ref{fig:payoff}(a)). A higher renewal value widens the interval with $f_T-f_U>0$, a lower co-repayment ratio shifts the peak upward and to the right, and without co-repayment the gap increases monotonically (Fig.~\ref{fig:payoff}(b)(c)). A lower lending share widens the interval of positive gaps; the payoff terms involving loan funds scale with the number of lending banks, whereas the renewal term requires only that one bank lend (Fig.~\ref{fig:payoff}(d)). Near the share where the gap turns negative (about 0.55--0.58), smaller populations have lower gaps, because the more negative finite-population correction in Eq.~\eqref{eq:split} outweighs a higher first term (Fig.~\ref{fig:payoff}(e)). The bank payoff $f_I$ increases with the trustworthy share and is zero at the break-even share $\rho_T^*$ (Fig.~\ref{fig:payoff}(f)).

Under full co-repayment, the payoff field without mutation defines three cases: no lending (case 1), partial lending (case 2) and full lending (case 3). At a fixed lending share, a trustworthy share at which $f_T-f_U$ changes from positive to negative is a stable rest point of the borrowers. Case 3 (full lending) applies if this rest point exists under full lending and lies above $\rho_T^*$. Otherwise, case 2 (partial lending) applies if, at $\rho_T^*$, $f_T-f_U$ is positive when exactly one bank lends and negative under full lending, and case 1 (no lending) applies in all remaining settings. Both $\rho_T^*$ and the rest point are interpolated linearly between neighboring states, and $f_T-f_U$ is evaluated only where both borrower types are present.

In the case 1 settings considered here, the trustworthy share falls below $\rho_T^*$, and banks incur losses and reduce lending. In case 2, the system moves among states with partial lending: below $\rho_T^*$, banks lend less, loans become smaller, renewal gains relative weight and the trustworthy share rises; as lending increases, the share falls again. Repayment at the partial-lending rest point is exactly $1/b$ without mutation, and long-run repayment is 81\%--90\% under the baseline parameters with mutation. For $Z=100$, $R=3$ and $\omega=1$, cases 1, 2 and 3 cover $1.00\leq V\leq1.50$, $1.55\leq V\leq2.30$ and $2.35\leq V\leq3.00$; these intervals come from the payoff field without mutation, and the stationary distribution with mutation describes the long-run behavior within each case.

\subsection{Stationary Distribution and Gradient of Selection}\label{sec:stat}
\begin{figure}[!tbp]
\centering
\includegraphics[width=\columnwidth]{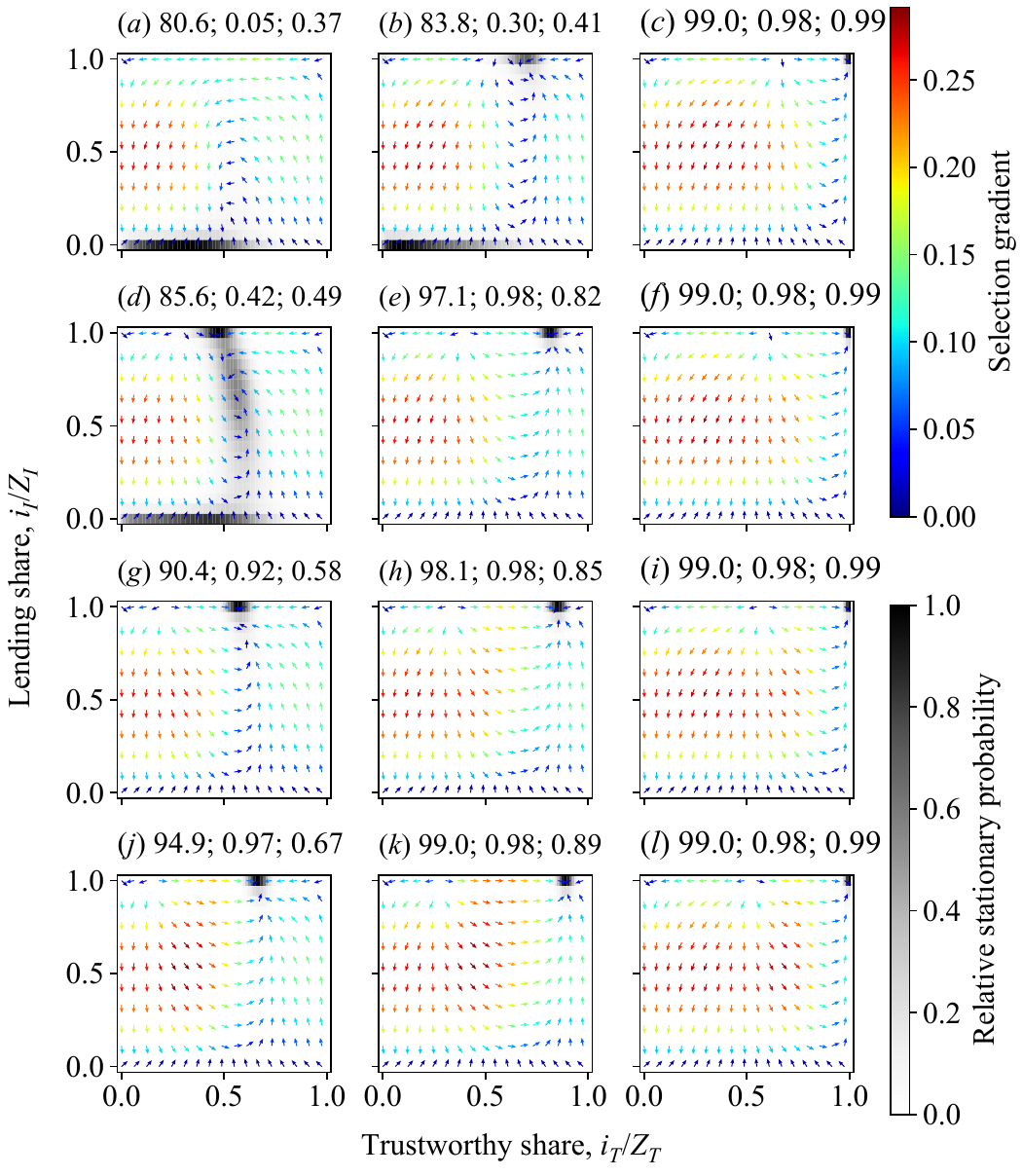}
\caption{Higher renewal value and a lower co-repayment ratio concentrate the stationary distribution at states with full lending and a high trustworthy share. Arrows show the direction of the expected change in the two shares. Color shows the magnitude of this change per update, multiplied by $Z$. Grayscale shows stationary probabilities normalized by the maximum in each panel. Rows correspond to $V=1.5$, 2.0, 2.35, and 3.0; columns to $\omega=1$, 0.5, and 0. The three numbers after each panel label are the long-run repayment rate, average lending share, and average trustworthy share. Repayment rates are percentages; both shares range from 0 to 1. $R=3$. \PAR.}\label{fig:grid}
\end{figure}

The stationary distribution and the gradient of selection show the three cases (Fig.~\ref{fig:grid}). Under full co-repayment, the stationary distribution is concentrated near the no-lending boundary at $V=1.5$, extends from that boundary toward a trustworthy share near 0.5 at $V=2.0$, and is concentrated near full lending at $V\geq2.35$. At the same renewal value, a lower co-repayment ratio leaves less room for free-riding and shifts it toward the corner where all banks lend and all borrowers are trustworthy. Without co-repayment, repayment is 99.0\% at all four renewal values.

\subsection{Average Frequencies and Average Payoffs}\label{sec:avg}
\begin{figure}[!tbp]
\centering
\includegraphics[width=\columnwidth]{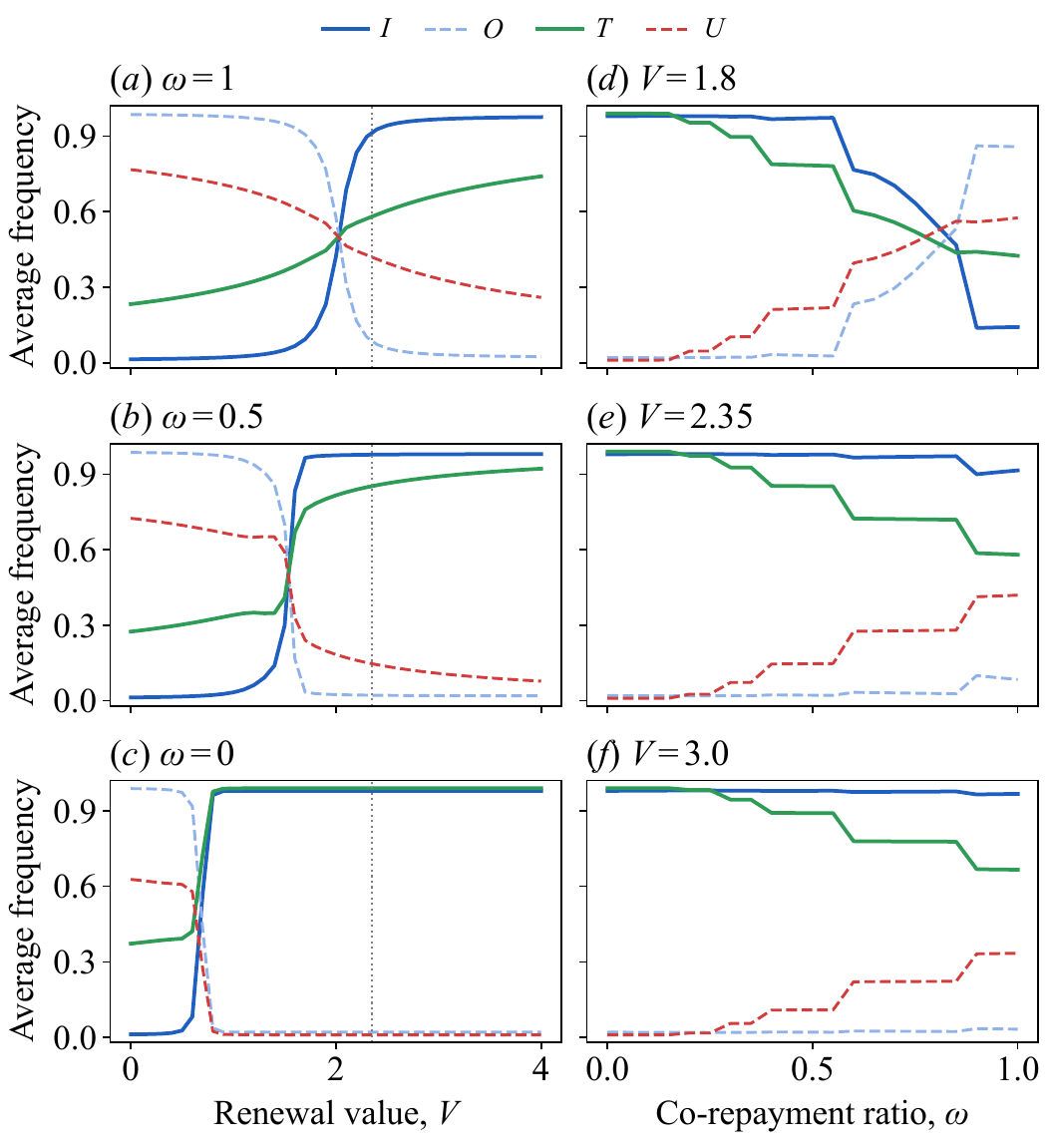}
\caption{Higher renewal value and a lower co-repayment ratio raise the average frequencies of lending and trustworthiness. \textit{(a)--(c)} Average frequencies as functions of $V$ for $\omega=1$, 0.5, and 0, respectively. Vertical dashed lines mark $V=2.35$. \textit{(d)--(f)} Average frequencies as functions of $\omega$ for $V=1.8$, 2.35, and 3.0, respectively. All panels share the strategy legend in \textit{(a)}. Frequencies of $I$ and $O$ are relative to the number of banks; frequencies of $T$ and $U$ are relative to the number of borrowers. All range from 0 to 1. $R=3$. \PAR.}\label{fig:freq}
\end{figure}

Under full co-repayment, the average lending share rises from 0.14 to 0.93 as $V$ increases from 1.8 to 2.4, mostly within case 2; with less co-repayment, the transition occurs at lower $V$ (Fig.~\ref{fig:freq}(a)--(c)). As the co-repayment ratio decreases, the trustworthy share rises in steps where the number of trustworthy borrowers needed for full repayment, $\lceil (k_T+k_U)b/c\rceil$, changes (Fig.~\ref{fig:freq}(d)--(f)).

\begin{figure}[!tbp]
\centering
\includegraphics[width=\columnwidth]{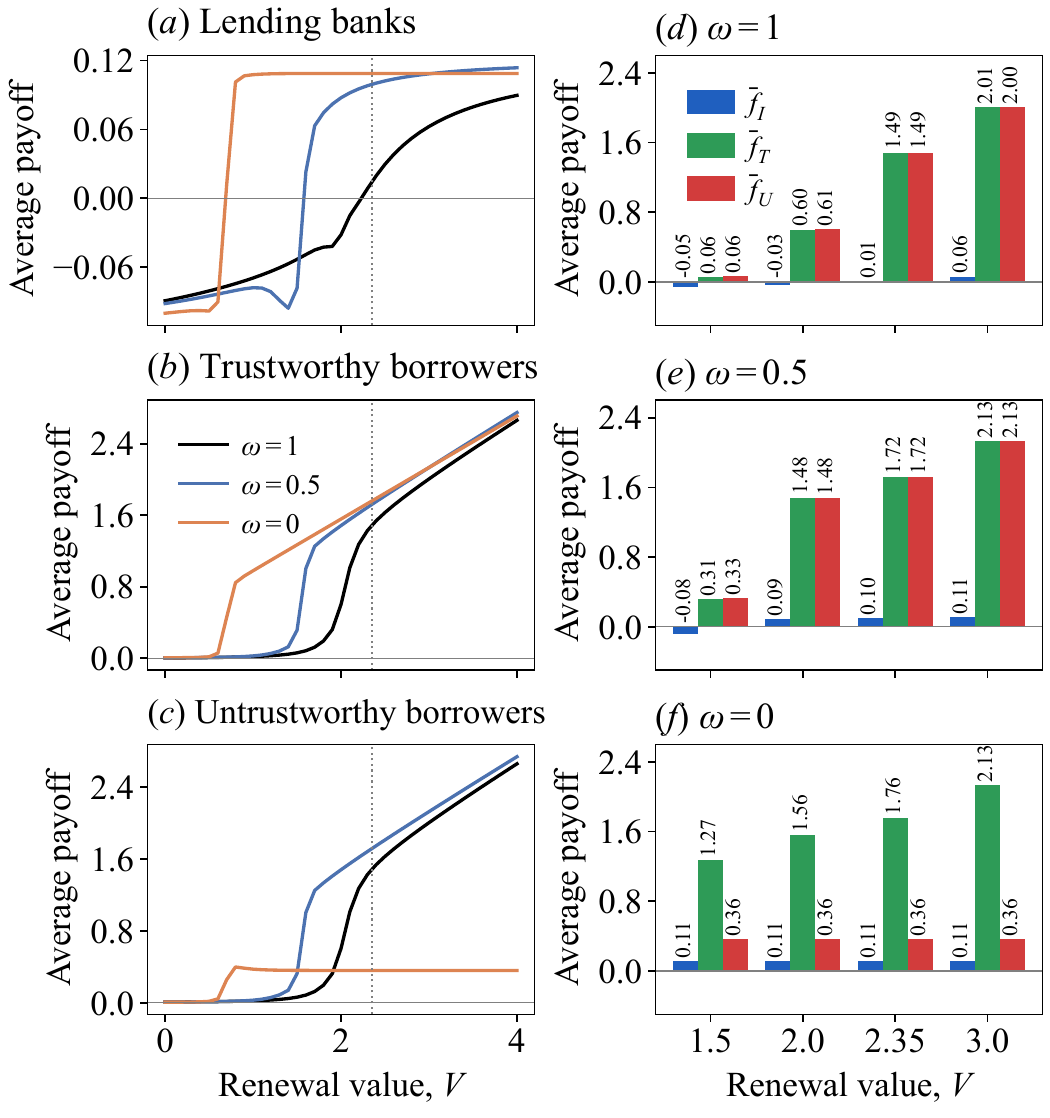}
\caption{With co-repayment, trustworthy and untrustworthy borrowers have nearly equal average payoffs, and the average payoff of strategy $I$ is close to zero. Without co-repayment and at $V=2.35$, the payoffs of strategies $T$ and $U$, averaged over states, are 1.76 and 0.36, respectively. \textit{(a)--(c)} Average payoffs of strategies $I$, $T$, and $U$ (lending banks, trustworthy borrowers, and untrustworthy borrowers) as functions of $V$, with a common $\omega$ legend in \textit{(b)}. \textit{(d)--(f)} Average payoffs at four renewal values for $\omega=1$, 0.5, and 0, respectively, with a common strategy legend in \textit{(d)}. The quantities $\bar f_I$, $\bar f_T$, and $\bar f_U$ are average strategy payoffs, normalized by $t_0=1$. $R=3$. \PAR.}\label{fig:payavg}
\end{figure}

With co-repayment ($\omega=1$ and 0.5), the system stays near the borrowers' stable rest point, so the two borrower types have nearly equal average payoffs whenever banks lend, and the average bank payoff is close to zero (Fig.~\ref{fig:payavg}). Without co-repayment, untrustworthy borrowers receive no renewal, and their average payoff (0.36 over states, 0.64 weighted by the borrowers using the strategy) is far below that of trustworthy borrowers (1.76).

%=====================================================================
\section{Calibration and Comparison With Field Data}\label{sec:calib}
\subsection{Data}\label{sec:data}
We use the public data of Sabin et al.\ \cite{sabin2026} on 1589 borrowing groups of a microfinance institution in Sierra Leone (2005--2011). The repayment rate is the share of a group's scheduled monthly payment repaid within 30 days, including co-repayment; it measures on-time repayment rather than eventual recovery. A group qualifies for another loan only after full repayment. Mean repayment falls from 97.9\% in the first loan cycle to 90.0\% and 90.8\% in the fourth and fifth (Table~S2). Low repayment is concentrated in group-cycles with no recorded subsequent loan (38\% of group-cycles but 86\% of those below 80\%), which is consistent with renewal conditional on full repayment, although such groups may also have left or borrowed again after the data end. The observed sample declines to 462 groups in cycle 4 and 197 in cycle 5, and the calibration target, 90.4\%, is the unweighted mean of these two cycle rates.

The data record loan terms (6-12 months, 2\% monthly interest) but not how interest was calculated; the two common methods imply $b\approx1.20$ or $1.11$ for cycles 4 and 5 (Section S2). We use $b=1.12$, close to the outstanding-balance value, and report 1.11, 1.20 and other values in Section S4. Repayment in cycles 4 and 5 is then only about one percentage point above the model's break-even rate $1/b=89.3\%$.

In loan cycle 1, 220, 369 and 975 groups have 3, 4 and 5 borrowers (98.4\% of all groups). With one more position that may be taken by a bank, model groups have $N=4$, 5 and 6.

\subsection{Parameter Calibration}\label{sec:param}
We set $\alpha=1/5.48\approx0.182$, where 5.48 is the mean model group size, so that a group has about one bank on average, $b=1.12$ and $t_0=1$. The return multiplier $R$ and renewal value $V$ are not directly observed. Monthly repayments are about 25\% of expected monthly profits \cite{sabin2026}, which for a 10-month loan implies profits of about 4.4--4.8 times the loan per cycle (Section S2), not all from the current loan, so we consider $R$ between 2 and 4 and report other values in Section S4.

\begin{figure}[!tbp]
\centering
\includegraphics[width=\columnwidth]{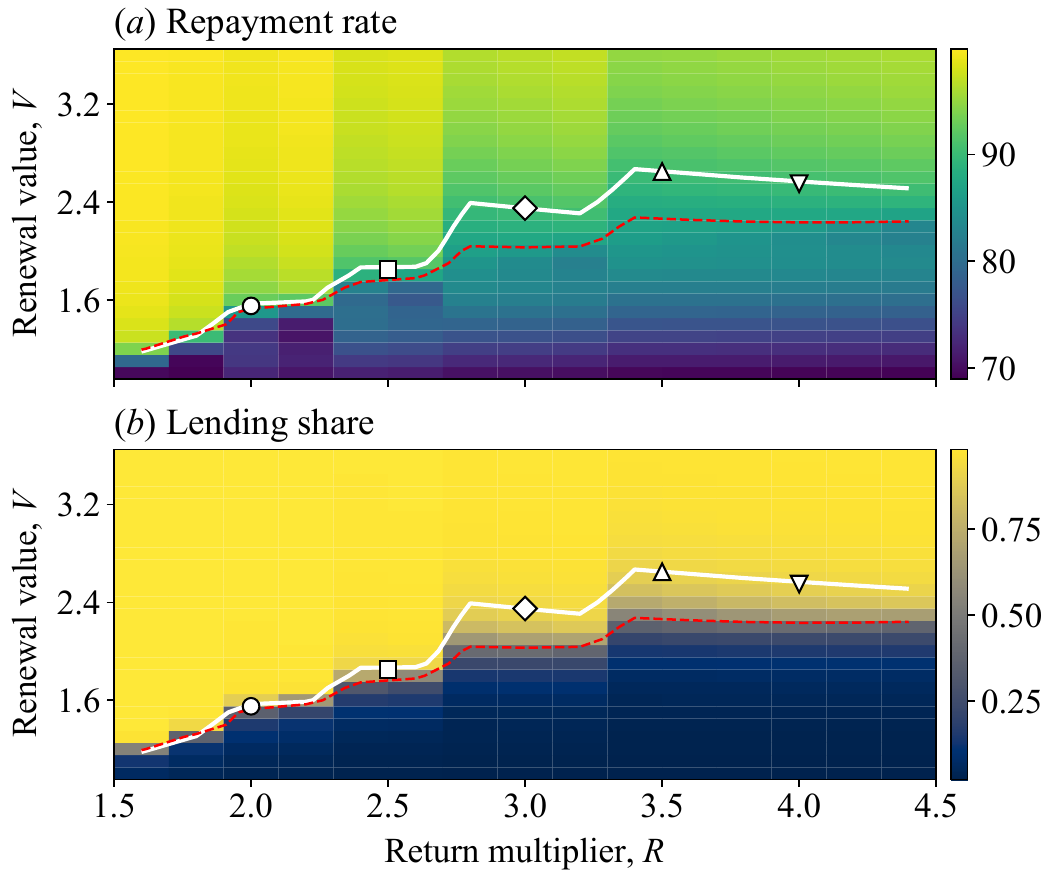}
\caption{The repayment target of 90.4\% can be matched by different pairs of $R$ and $V$, so it cannot identify them separately. \textit{(a)} Long-run repayment rate, with the color scale in percent and the white contour at 90.4\%. The white contour is interpolated from a grid with steps of 0.2 in $R$ and 0.1 in $V$. \textit{(b)} Average lending share of banks, with the color scale from 0 to 1 and the red dashed contour at a lending share of 0.5. The five symbols denote the parameter sets in Table~S3. \PAR.}\label{fig:calib}
\end{figure}

For each $R$, we select the grid value of $V$ whose long-run repayment rate is closest to 90.4\% (Algorithm~\ref{alg:cf}); different $(R,V)$ pairs fit this target about equally well (Fig.~\ref{fig:calib}(a)), so it cannot identify $R$ and $V$ separately. We use five calibrated pairs, $(R,V)=(2,1.55)$, $(2.5,1.85)$, $(3,2.35)$, $(3.5,2.65)$ and $(4,2.55)$, with $(3,2.35)$ as the baseline; their long-run repayment rates are 90.2\%--90.4\%, but their lending shares, which the field data do not record, range from 0.64 to 0.92 (Fig.~\ref{fig:calib}(b); Table S3).

A funded borrower receives about 0.35 units of capital on average, so the calibrated renewal values equal the business surplus $(R-b)\times0.35$ from 2.5--5.0 loans (Table S3) and can be read as the present value of future loans. The model rate weights groups by the amount due, whereas the field rate weights groups equally within each cycle; calibrating to the equally weighted rate moves the $R=3$, 3.5 and 4 sets just into case 2 and leaves the directions of the four main counterfactual effects unchanged (Section S4).

\subsection{Comparison Between the Model and the Field}\label{sec:fit}
\begin{figure}[!tbp]
\centering
\includegraphics[width=\columnwidth]{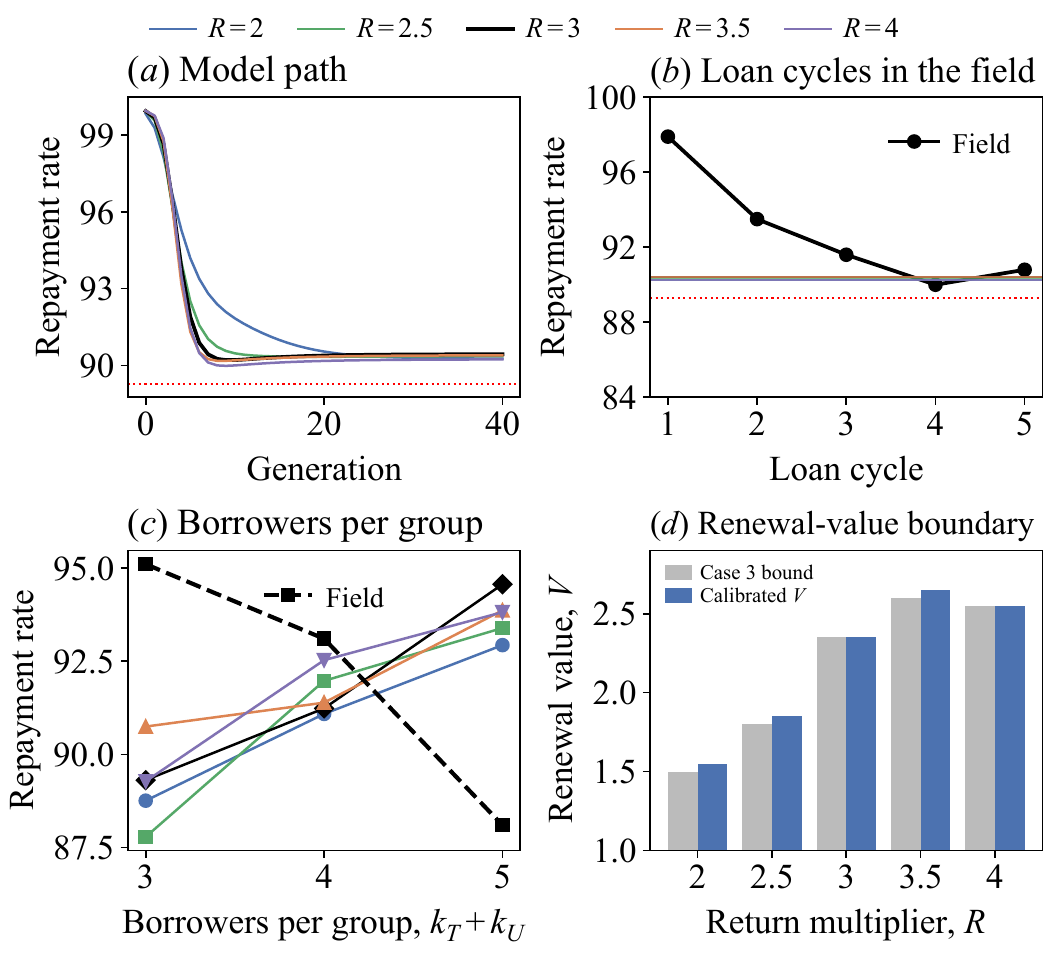}
\caption{After matching long-run repayment, the model's expected path declines and then stabilizes, consistent with the shape in the field data. At a gross interest rate of 1.12, the calibrated points lie near the boundary between cases 2 and 3. ($a$) Expected repayment from a lending share of 0.95 and a trustworthy share of 0.96, with time measured in generations. ($b$) Field repayment by loan cycle; colored horizontal lines indicate the model's long-run rates. ($c$) Repayment by number of borrowers; field values cover cycle 3 onward and are shown by the black dashed line. ($d$) Lower bound on renewal value for case 3 and the calibrated renewal value. Repayment rates in \textit{(a)--(c)} are percentages; the red dotted lines in ($a$) and ($b$) mark $100/b$. Colored curves share the parameter-set legend in \textit{(a)}, indexed by baseline $R$; corresponding $V$ values and long-run outcomes are in Table~S3. \PAR.}\label{fig:field}
\end{figure}

Two features of the data are not targeted (Fig.~\ref{fig:field}). First, from high trust, expected model repayment falls from 99.9\% to 90.0\%--91.8\% within 10 generations and then stabilizes, a shape similar to the decline of mean repayment across field loan cycles. At a high trustworthy share, an untrustworthy borrower rarely prevents full repayment and keeps renewal while others repay for it, so its strategy spreads; the decline stops near the borrowers' stable rest point, where borrowers are more often pivotal and banks are near break-even. Only the shapes can be compared: many models decline from initial states above their stationary levels, low field repayment is concentrated in groups without a recorded subsequent loan, and model generations are not loan cycles.

Second, model repayment rises weakly with group size (87.8\%--90.7\%, 91.1\%--92.5\% and 92.9\%--94.6\% for 3, 4 and 5 borrowers), whereas field repayment from cycle 3 onward falls (95.1\%, 93.1\% and 88.1\%) (Fig.~\ref{fig:field}(c)). With borrowers drawn from one population of fixed composition, the conditional Jensen inequality gives larger groups a weakly higher expected repayment rate (Section~S1.3), so the model's trust incentives cannot explain the field gradient.

\subsection{Position of the Calibrated Points in Parameter Space}\label{sec:pos}
All five calibrated renewal values lie at or one grid step above the lower bound of case 3 (Fig.~\ref{fig:field}(d); Table~S3). Under the baseline parameters, repayment is 81\%--90\% in case 2 and higher further inside case 3 (94.9\% at $V=3$), whereas the target is only about one percentage point above $1/b$. At the calibrated points, most banks lend, but banks that lend earn only 0.011--0.013 on average and the two borrower types earn almost the same: free-riding offsets the advantage of trustworthy borrowers. Because the points lie near the boundary, small changes in renewal value, the renewal threshold or the gross interest rate can cut lending sharply (Section~\ref{sec:contract}).

%=====================================================================
\section{Counterfactual Analysis}\label{sec:cf}
From each calibrated parameter set, we change contract terms, liability rules and environmental conditions one at a time and compute long-run outcomes and recovery times (Algorithm~\ref{alg:cf}). Table~S4 summarizes the main results, and Section~S4 reports their sensitivity to the target, $b$, $R$ and the specification of renewal value.

\begin{algorithm}[!t]
\caption{Calibration and counterfactual analysis}\label{alg:cf}
\begin{algorithmic}[1]
\Require Field group sizes; $b=1.12$, $\alpha=1/5.48$ (Section~\ref{sec:calib}); other parameters in Table~S1; target $r^*=90.4\%$; $\mathcal R=\{2,2.5,3,3.5,4\}$; $\mathcal V=\{0,0.05,\ldots,5\}$; rule variants; initial state $s_0$; transition matrix $\tilde P$ during a shock or suspension of $g_s$ generations, with $P$ and $\bar p$ those of the rule without it; tolerances $\epsilon_I=0.05$, $\epsilon_T=0.03$. For a distribution $p$, $\rho_I(p)=\sum_sp_si_I/Z_I$ and $\rho_T(p)=\sum_sp_si_T/Z_T$
\Ensure Calibrated pairs $(R,V_R)$; long-run outcomes and recovery times of each rule variant
\For{each $R\in\mathcal R$} \Comment{Calibration}
\State $V_R\gets\arg\min_{V\in\mathcal V}|r(R,V)-r^*|$, where $r(R,V)$ is the long-run repayment rate from Algorithm~\ref{alg:chain}
\EndFor
\For{each $(R,V_R)$ and rule variant} \Comment{Counterfactuals}
\State Run Algorithm~\ref{alg:chain} under the variant (Section~\ref{sec:model}) to obtain $P$, $\bar p$, $\bar\rho_I$, $\bar\rho_T$ and the long-run outcomes
\If{a recovery time is reported}
\State $G\gets P^Z$ \Comment{One generation}
\If{recovery is from an initial state $s_0$}
\State $p\gets$ point mass at $s_0$; $g\gets0$; $\epsilon_T'\gets\epsilon_T$
\Else \Comment{Shock or suspension}
\State $p\gets\bar p\tilde P^{Zg_s}$; $g\gets g_s$; $\epsilon_T'\gets\infty$
\EndIf
\State $g_{\mathrm{last}}\gets g-1$
\While{$\|p-\bar p\|_1\geq\min\{\epsilon_I,\epsilon_T'\}$}
\If{$|\rho_I(p)-\bar\rho_I|\geq\epsilon_I$ or $|\rho_T(p)-\bar\rho_T|\geq\epsilon_T'$}
\State $g_{\mathrm{last}}\gets g$ \Comment{Outside the tolerance}
\EndIf
\State $p\gets pG$; $g\gets g+1$
\EndWhile
\State Recovery time $\gets g_{\mathrm{last}}+1$
\EndIf
\EndFor
\end{algorithmic}
\end{algorithm}

\subsection{Contract Terms: Gross Interest Rate, Renewal Value and Renewal Threshold}\label{sec:contract}
\begin{figure}[!tbp]
\centering
\includegraphics[width=\columnwidth]{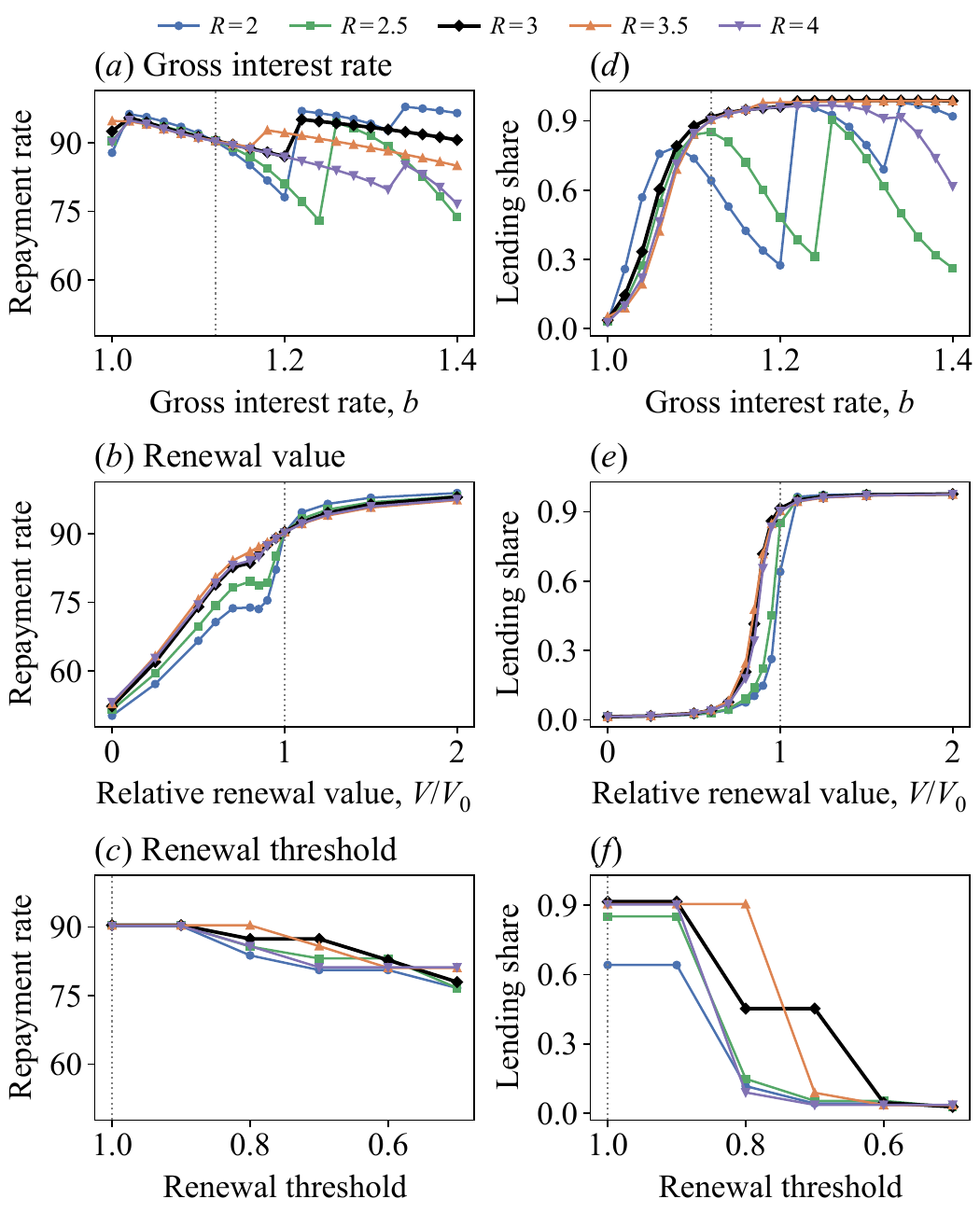}
\caption{Banks reduce lending when the gross interest rate or renewal value falls, or when the renewal threshold is lowered. ($a$) and ($d$) Gross interest rate $b$. ($b$) and ($e$) Relative renewal value $V/V_0$, where $V_0$ is the calibrated value for each parameter set. ($c$) and ($f$) Group repayment rate required for renewal; the horizontal axis runs toward progressively lower thresholds. The left column shows long-run repayment rates in percent, and the right column shows average lending shares from 0 to 1. All panels share the five-set legend in ($a$), indexed by baseline $R$. Parameter values are listed in Table~S3. Vertical dashed lines mark baseline values. \PAR.}\label{fig:contract}
\end{figure}

A lower gross interest rate makes lending less profitable: at $b=1.04$, the lending share falls to 0.19--0.57, whereas repayment rises by 3.6--5.4 percentage points, because loans become smaller and the relative payoff advantage of the trustworthy strategy increases (Fig.~\ref{fig:contract}). Because the long-run repayment rate counts only funded groups, it must be read together with lending. A higher $b$ raises the burden on trustworthy borrowers and usually lowers repayment. At $b=kR/n$, however, $k$ trustworthy borrowers exactly repay a group of $n$ borrowers; above it, one more trustworthy borrower is needed, borrowers are more often pivotal, and repayment jumps up (Fig.~\ref{fig:contract}(a); Table~S5).

Lending contracts rapidly as renewal value falls. A 15\% reduction lowers the lending share from 0.64--0.92 to 0.10--0.48 in the five sets, and below 0.7 times the calibrated value lending almost stops (Fig.~\ref{fig:contract}(b)(e)), whereas a 25\% increase raises repayment by 3.6--6.3 percentage points (Table~S4). Because the calibrated points lie near the boundary between cases 2 and 3, a small reduction moves the system into case 2 or even case 1; the size of this effect depends on $b$ and the target; after the same reduction, the lending share remains 0.98 with a target of 98.4\% and is 0.11--0.92 when the model is recalibrated at $b=1.20$ (Tables~S6 and S7).

A lower renewal threshold reduces both repayment and lending, because renewal after partial repayment weakens the incentive of a pivotal borrower: at 0.7, repayment falls by 3.0-9.6 percentage points and the lending share is at most 0.45, whereas a threshold of 0.9 changes nothing (Fig.~\ref{fig:contract}(c)(f)).

\subsection{Liability Rules}\label{sec:liab}
\begin{figure}[!tbp]
\centering
\includegraphics[width=\columnwidth]{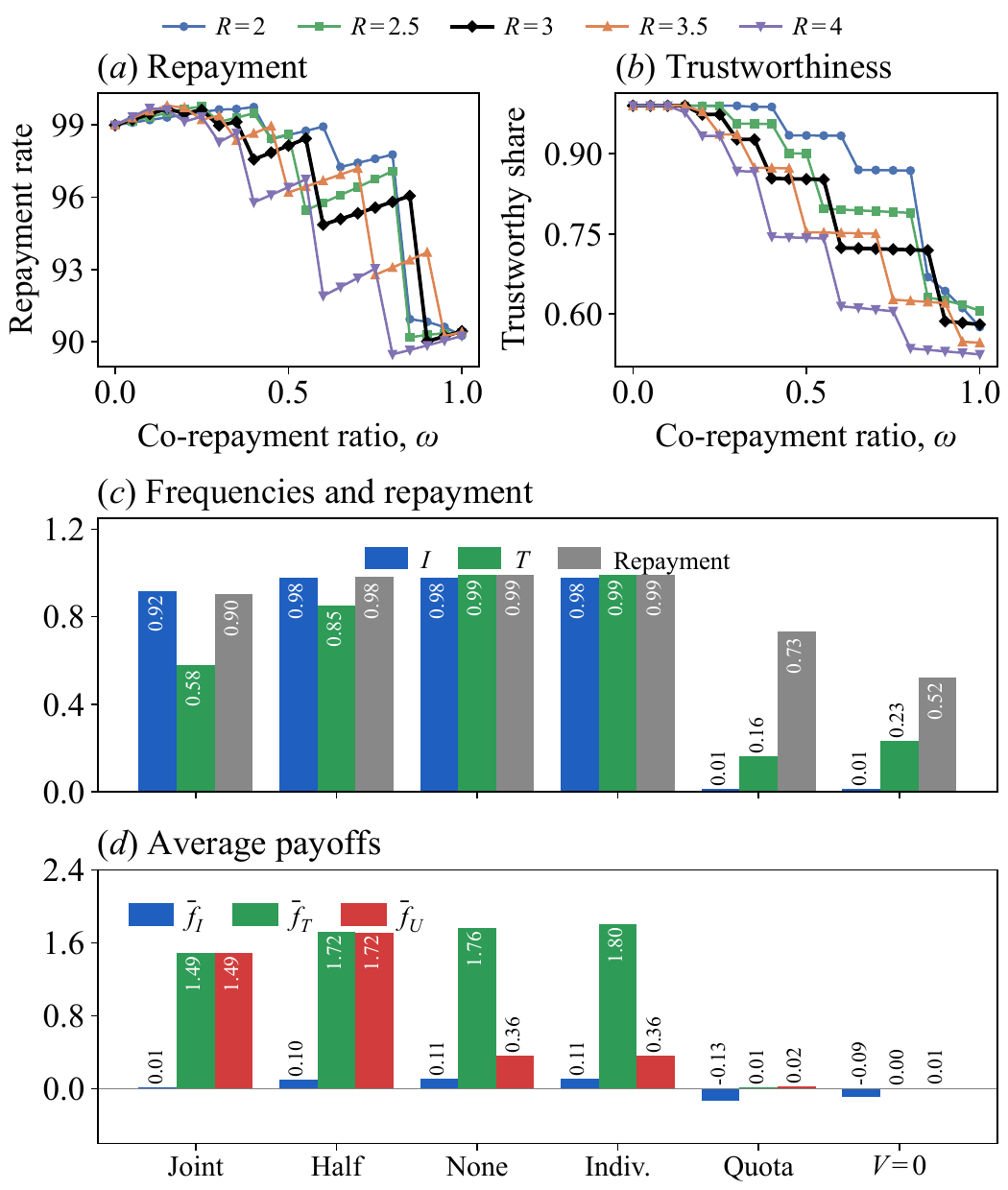}
\caption{A lower co-repayment ratio generally raises repayment, but the change is stepwise and nonmonotonic. Under the baseline parameters, lending remains low with either the quota rule or zero renewal value. ($a$) and ($b$) Effects of $\omega$ on long-run repayment and the average trustworthy share. Both panels use the five-set legend in ($a$). Parameter values are in Table~S3, and repayment is in percent. ($c$) and ($d$) Six liability rules under the baseline parameters. In ($c$), blue, green and gray bars show the average lending share, average trustworthy share and repayment rate divided by 100, respectively, all from 0 to 1. Panel ($d$) shows the average payoff of each strategy. Horizontal-axis labels denote Joint, full co-repayment; Half, partial co-repayment with $\omega=0.5$; None, no co-repayment with $\omega=0$; Indiv., individual liability; Quota, the quota rule with $\kappa=16$; and $V=0$, no renewal value. \PAR.}\label{fig:liab}
\end{figure}

Reducing the co-repayment ratio generally raises repayment, because it leaves less room for free-riding, but in steps and not monotonically, as the number needed for full repayment, $\lceil (k_T+k_U)b/c\rceil$, changes. In all five sets, repayment exceeds the full co-repayment level at ratios of 0.75 or below (Fig.~\ref{fig:liab}). It is highest under partial co-repayment ($\omega=0.1$--0.4, 99.7\%--99.8\%), not under no co-repayment (99.0\%), consistent with the finding that partial joint liability can outperform full joint liability \cite{allen2016}.

No co-repayment and individual liability both give repayment of 99.0\% and a lending share of 0.98 in all five sets; under both rules, untrustworthy borrowers never receive renewal (Fig.~\ref{fig:liab}(c) and (d)). Under the quota rule, untrustworthy borrowers also share the additional loan, and lending nearly stops (lending share 0.01--0.02 at $\kappa=16$), as it does without renewal value; for loan increases up to $\kappa=64$, the lending share stays below 0.12 in all five sets, so the quota rule cannot replace renewal value. These comparisons have the same direction in all five sets (Table~S4).

\subsection{Co-Repayment and Recovery From Low Trust}\label{sec:ins}
\begin{figure}[!tbp]
\centering
\includegraphics[width=\columnwidth]{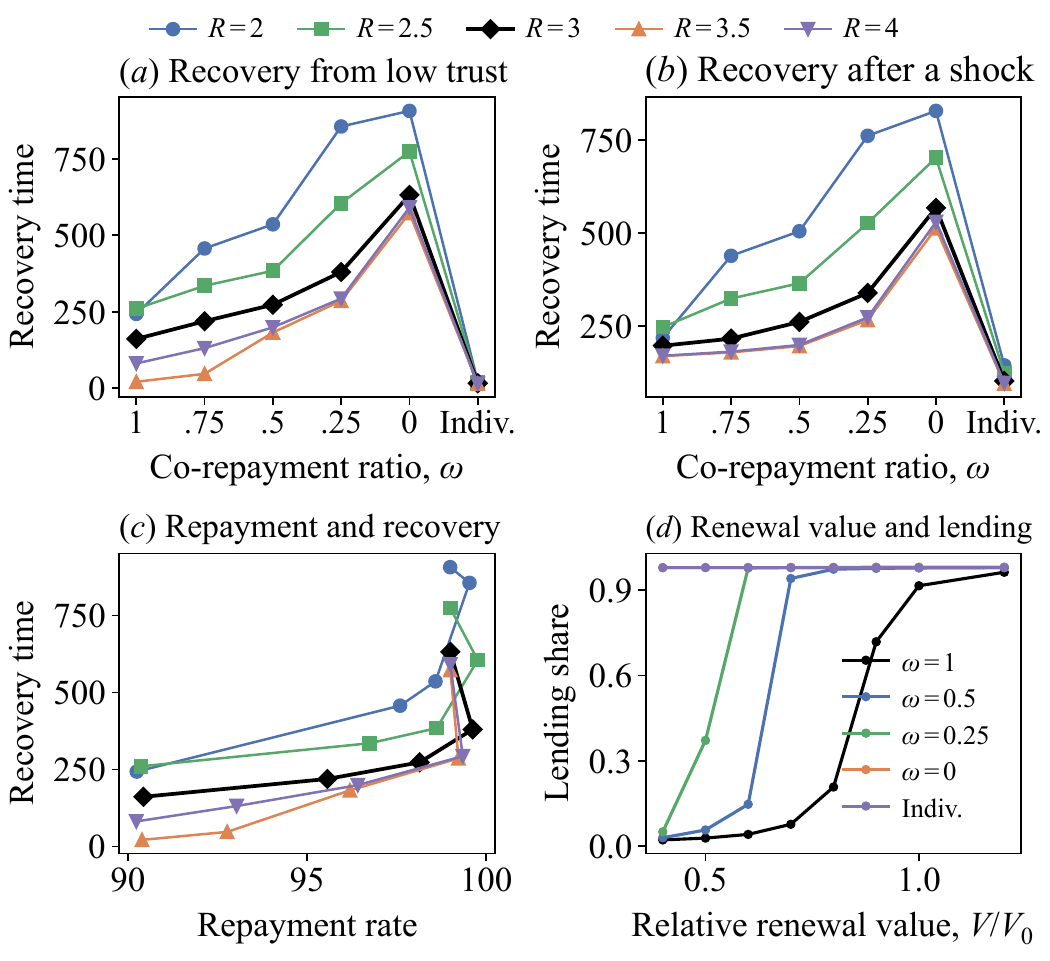}
\caption{Compared with no co-repayment, full co-repayment gives faster recovery at the cost of lower long-run repayment; partial co-repayment ($\omega=0.25$) improves both outcomes relative to no co-repayment. \textit{(a)} Recovery time from a lending share of 0.95 and a trustworthy share of 0.2. \textit{(b)} Recovery time from the onset of a shock that lowers the return multiplier to 0.9 for 10 generations. \textit{(c)} Recovery time in \textit{(a)} on the vertical axis versus long-run repayment on the horizontal axis; markers on the black curve correspond, from left to right, to $\omega=1$, 0.75, 0.5, 0 and 0.25. \textit{(d)} Effect of relative renewal value on lending under the baseline parameters; the curves for no co-repayment and individual liability coincide. Panels \textit{(a)--(c)} share the parameter-set legend in \textit{(a)}; values are in Table~S3. Time is in generations, repayment is in percent, and lending shares range from 0 to 1. Indiv. denotes individual liability. \PAR.}\label{fig:ins}
\end{figure}

Full co-repayment gives lower long-run repayment but faster recovery than no co-repayment (Fig.~\ref{fig:ins}). At the baseline mutation rate, recovery from low trust takes 21--260 generations under full co-repayment and 573--907 without co-repayment, and it lengthens as the ratio falls in all five sets (Fig.~\ref{fig:ins}(a)). With a common target, the earliest generation from which the expected lending share stays at or above 0.50, full co-repayment again recovers before one-half, one-quarter and no co-repayment in all five sets (Table~S8).

After a 10-generation shock that lowers $R$ to 0.9, below $b$, recovery measured from the onset takes 169--247 generations under full co-repayment and 513--829 without co-repayment (Fig.~\ref{fig:ins}(b)), and the average payoff across all banks, summed over generations 0--900, is 4.1--5.9 and 24.4--35.0 lower, respectively, than at the stationary distribution.

One-quarter co-repayment ($\omega=0.25$) raises long-run repayment from 99.0\% to 99.2\%--99.8\% and recovers faster than no co-repayment in all five sets (Fig.~\ref{fig:ins}(c)), so the trade-off between long-run repayment and recovery lies between full and one-quarter co-repayment.

Without co-repayment, any untrustworthy borrower blocks renewal for the whole group. This is a strong incentive when the trustworthy share is high, but at a low share fully trustworthy groups are rare and the share recovers slowly through mutation. Full co-repayment lets a few trustworthy borrowers preserve renewal for the group, which speeds recovery but also lets untrustworthy borrowers free-ride. No co-repayment has one advantage: under the baseline parameters, it sustains lending at lower renewal values (Fig.~\ref{fig:ins}(d)).

Under individual liability, there is no joint default, and recovery takes only 15--21 generations from low trust and 95--144 from the onset of the shock to 0.9, less than under any co-repayment ratio examined.

\subsection{Common Shocks and Renewal Suspension}\label{sec:shock}
\begin{figure}[!tbp]
\centering
\includegraphics[width=\columnwidth]{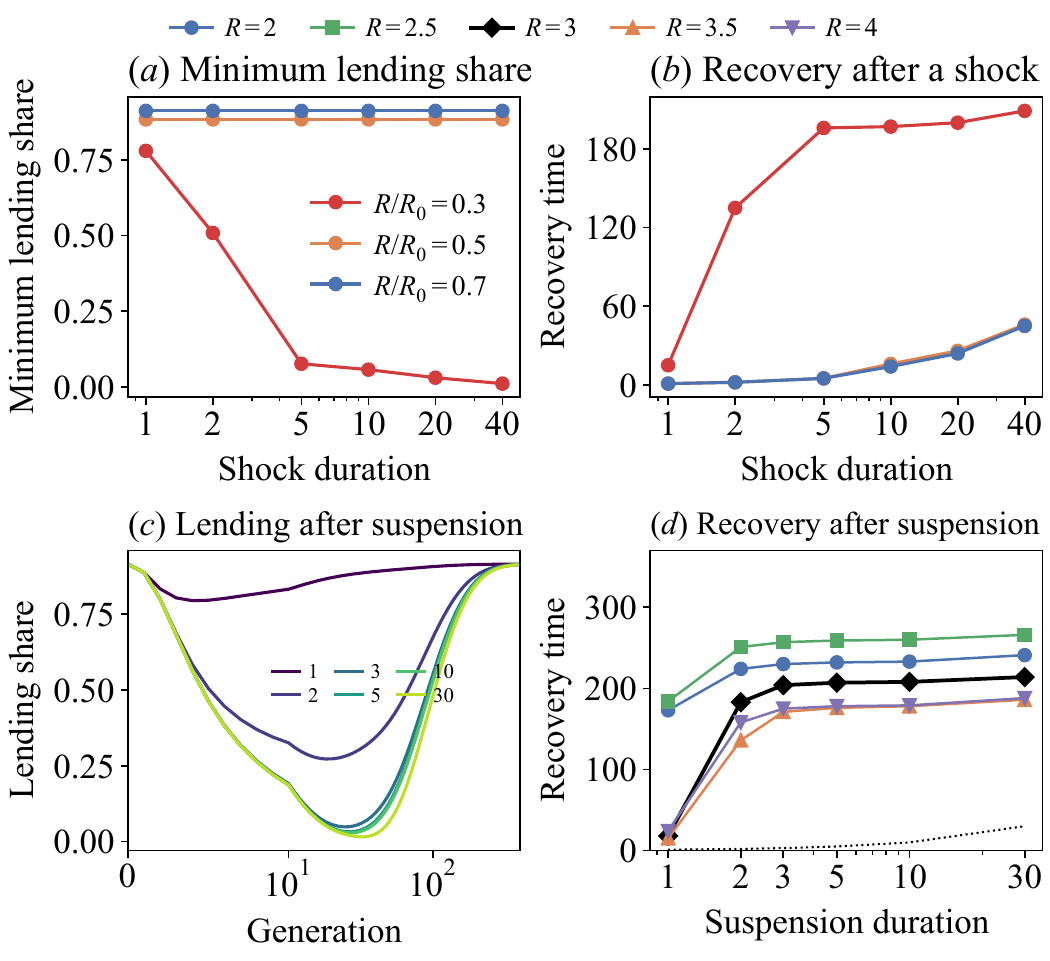}
\caption{A renewal suspension of 3 generations can almost stop lending, with recovery taking more than 170 generations at the baseline mutation rate. \textit{(a)(b)} Minimum lending share and recovery time under return-multiplier shocks of different strengths, using the baseline parameters. Both panels share the shock-strength legend in \textit{(a)}, with $R_0$ denoting the baseline return multiplier. \textit{(c)} Expected lending paths after renewal suspension; legend values 1, 2, 3, 5, 10 and 30 are suspension durations. \textit{(d)} Recovery time versus suspension duration for the five parameter sets. The legend identifies each set by baseline $R$, with corresponding $V$ values in Table~S3; the dotted line marks recovery time equal to suspension duration. Shock duration, suspension duration, evolutionary time and recovery time are measured in generations. Recovery time is measured from the start of the shock or suspension. Lending shares range from 0 to 1. \PAR.}\label{fig:shock}
\end{figure}

Under the baseline parameters, a common shock that lowers the return multiplier to 0.3 times its value, below $b$, prevents full repayment, removes renewal and sharply reduces both the trustworthy and lending shares; for shocks of 5 generations or longer, recovery takes about 200 generations (Fig.~\ref{fig:shock}(a)(b)). Milder shocks, to 0.5 or 0.7 times, make borrowers pivotal more often, and lending recovers within 6 generations after the shock.

Under the baseline parameters, suspending renewal for 2, 5 or 10 generations reduces lending more than a shock of the same duration to 0.3 times the return multiplier (Fig.~\ref{fig:shock}(a)(c)). At the baseline mutation rate, a 3-generation suspension lowers the lending share to 0.04--0.08 in the five sets, and recovery takes 171--257 generations, more than 50 times the suspension (Fig.~\ref{fig:shock}(c)(d)): without renewal value, the trustworthy share falls rapidly, banks reduce lending, and near the no-lending boundary the trustworthy share must recover before lending can. All these effects are temporary.

\subsection{Return Multiplier and Investor Share}\label{sec:resp}
\begin{figure}[!tbp]
\centering
\includegraphics[width=\columnwidth]{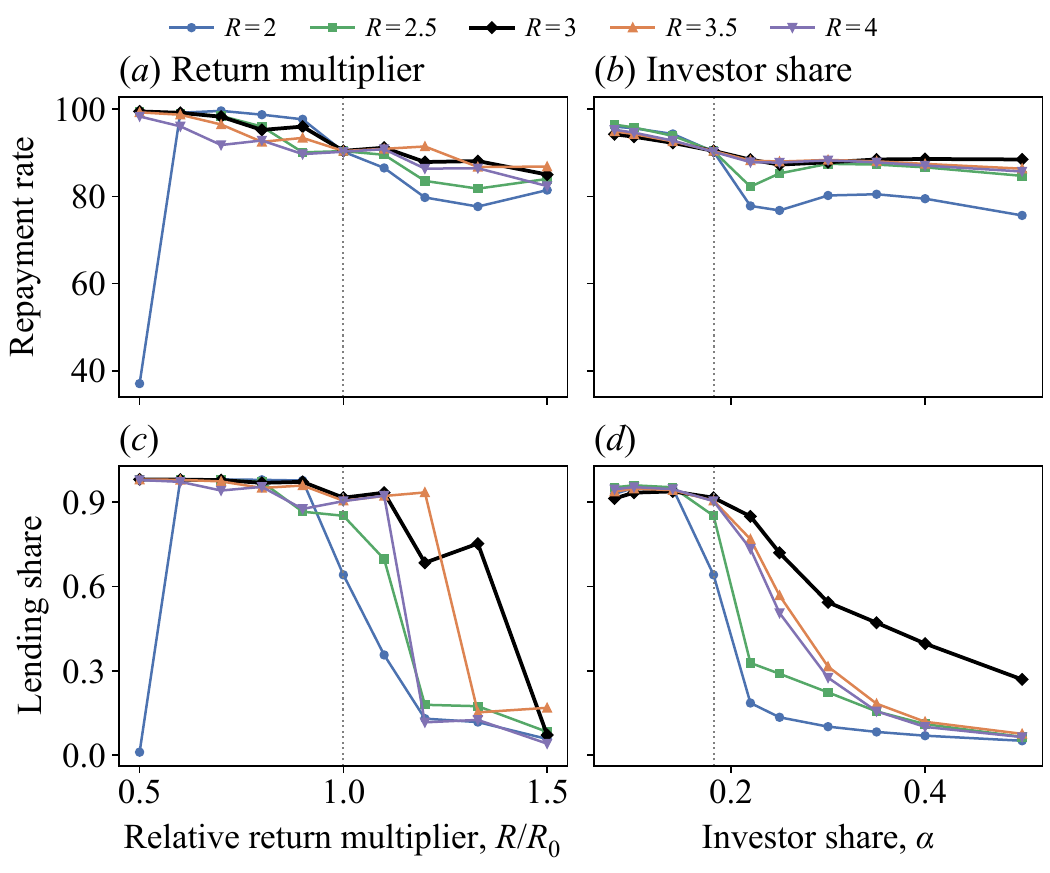}
\caption{An investor share above the baseline value reduces both repayment and lending. Raising the return multiplier by one-third lowers repayment; the effect of a 20\% increase depends on whether an integer step is crossed. \textit{(a)(c)} Relative return multiplier $R/R_0$, where $R_0$ is the value of $R$ for each parameter set. \textit{(b)(d)} Investor share $\alpha$. The upper row shows long-run repayment rates in percent, and the lower row shows average lending shares from 0 to 1. All panels share the five-set legend in \textit{(a)}, indexed by baseline $R$; $V$ values are in Table~S3. Vertical dashed lines mark $R=R_0$ and the baseline value of $\alpha$. Other parameters: $Z=100$, $N=4,5,6$ (220, 369 and 975 groups), $t_0=1$, $b=1.12$, $\beta=10$, $\mu=0.01$.}\label{fig:resp}
\end{figure}

Raising the return multiplier by one-third lowers both repayment and lending, because fewer trustworthy borrowers are needed for full repayment, which allows more free-riding; the effect also has integer steps where $R$ crosses $nb/k$, with $k$ the number of trustworthy borrowers needed for full repayment (Fig.~\ref{fig:resp}(a)(c); Tables~S4 and S5).

Raising the investor share above its baseline lowers repayment and lending, and lowering it raises repayment (Fig.~\ref{fig:resp}(b)(d); Table~S4): with more lending banks per group, each borrower receives more capital, so not repaying pays more relative to renewal value.

\subsection{Robustness}\label{sec:robust}
\begin{figure}[!tbp]
\centering
\includegraphics[width=\columnwidth]{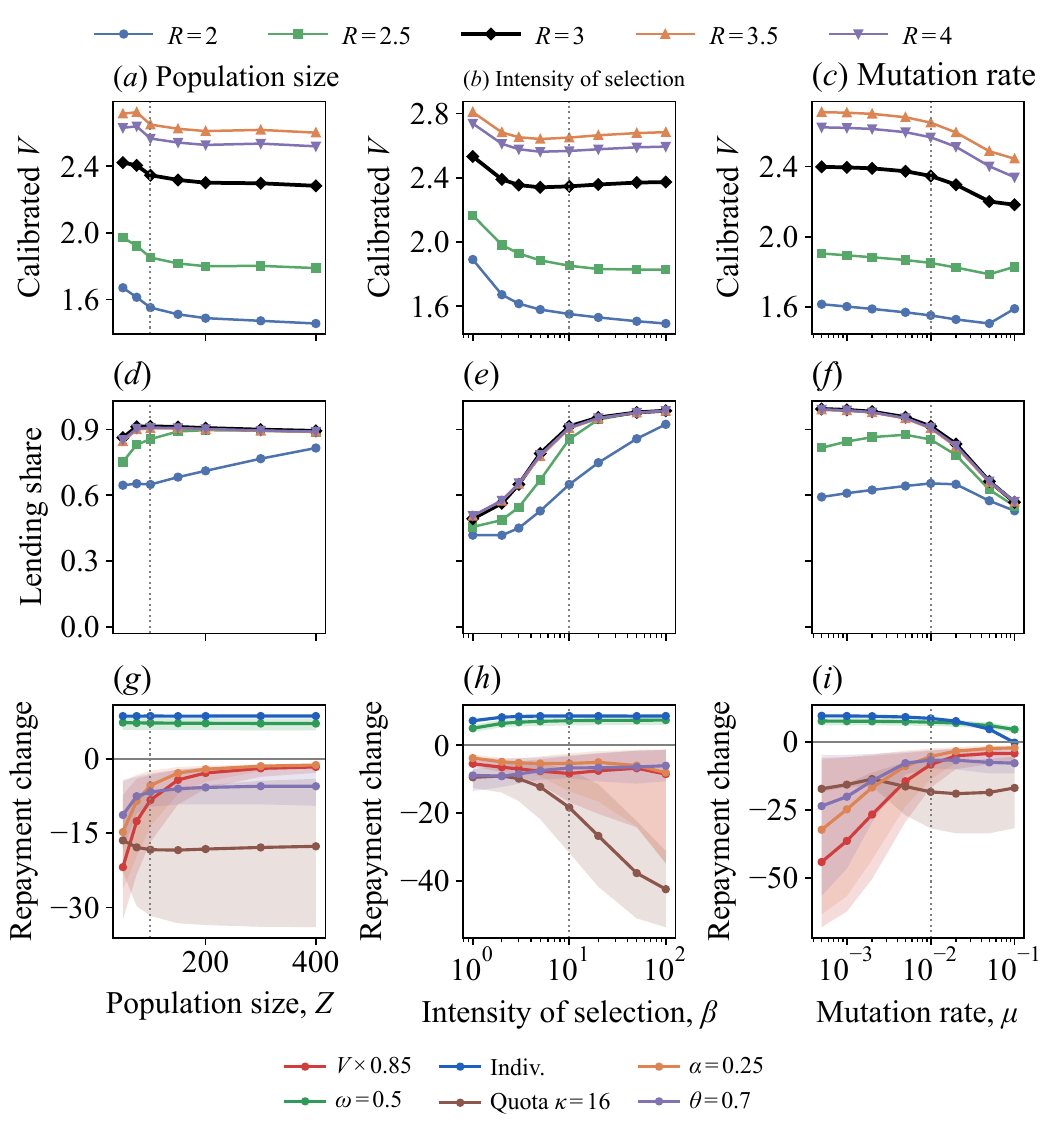}
\caption{After recalibrating renewal value at each population size, intensity of selection and mutation rate, the six long-run counterfactuals retain their directions, except for individual liability at $\mu=0.1$. \textit{(a)--(c)} Renewal value calibrated to a target of 90.4\%. \textit{(d)--(f)} Average lending share after calibration. Panels \textit{(a)--(f)} share the upper legend for $R$. \textit{(g)--(i)} Changes in long-run repayment under the six counterfactuals, in percentage points. Solid lines show averages across the five parameter sets, and shaded areas show their ranges; all three panels share the lower legend. Indiv. denotes individual liability, Quota the quota rule, and $\theta$ the renewal threshold. Vertical dashed lines mark baseline values. Other parameters: $\alpha=0.182$, $N=4,5,6$ with 220, 369 and 975 groups, $t_0=1$, $b=1.12$.}\label{fig:robust}
\end{figure}

At each population size, intensity of selection and mutation rate, we recalibrate $V$ to 90.4\% and recompute the counterfactuals (Fig.~\ref{fig:robust}). Within the range examined, the calibrated $V$ decreases slightly with population size, consistent with the finite-population correction in Eq.~\eqref{eq:split}; weaker selection lowers lending, and lending is lower at $\mu=0.1$ than at $\mu=0.01$ in all five sets, although for $R=2$ and 2.5 it first rises with $\mu$ at low mutation rates (Fig.~\ref{fig:robust}(f)); the lending share is at least 0.41.

In each one-parameter sweep of $Z$, $\beta$ and $\mu$, the six long-run counterfactuals keep their directions, except individual liability at $\mu=0.1$, where the mutation--selection balance limits the trustworthy share to about 0.9 and repayment is slightly below the baseline (Fig.~\ref{fig:robust}(g)--(i)). Recovery depends largely on mutation: each doubling of $\mu$ roughly halves recovery time from low trust under full co-repayment, so recovery times are best used to compare rules. For the baseline set, full co-repayment recovers faster than no co-repayment at $\mu=0.005$, 0.01 and 0.02 (Table~S10).

%=====================================================================

\section{Discussion and Conclusions}\label{sec:conc}
We introduce co-repayment and threshold renewal into a finite-population hierarchical NTG. Under full co-repayment, trustworthy borrowers have a payoff advantage only when pivotal, and the payoff field without mutation defines three cases: no lending, partial lending and full lending. Calibration to Sierra Leone's later-cycle repayment rate of 90.4\% at $b=1.12$ places all five parameter sets near the boundary between partial and full lending.

Because banks near this boundary are close to break-even, a 15\% reduction in renewal value, which weakens the advantage of trustworthy borrowers, lowers the lending share to 0.10--0.48 across the five sets; the size of the decline depends on $b$ and the target. A 3-generation renewal suspension takes 171--257 generations to recover from at the baseline mutation rate; recovery time varies with the mutation rate, and generations are not loan cycles. Full co-repayment recovers faster from low trust than no co-repayment but gives lower long-run repayment, whereas partial co-repayment ($\omega=0.25$) improves on no co-repayment in both respects and on full co-repayment in long-run repayment, consistent with the finding that partial joint liability can be preferable to full joint liability \cite{allen2016}. Co-repayment rules should therefore be compared on both long-run repayment and recovery.

From high trust, the model's repayment path declines and then stabilizes, as in the field, but this alone cannot distinguish payoff-driven imitation from the decline in cooperative motivation proposed by Sabin et al.\ \cite{sabin2026}. The model's group-size gradient is opposite to the field gradient, so its trust incentives cannot explain the observed relationship, which peer monitoring, coordination costs or peer selection may affect \cite{ghatak1999}; random assignment of group sizes could test the prediction.

With a fixed renewal value, reduced lending makes each loan smaller and strengthens the relative renewal incentive. When renewal value is instead proportional to the current lending share, recalibration gives a lending share of only 0.10--0.12, although the four main counterfactual effects keep their directions (Section~S4). Individual liability performs well here because the lender observes each borrower's repayment at no cost; the model has no screening or monitoring costs, which motivate joint liability in theory \cite{stiglitz1990,ghatak1999}. The model also re-matches individuals at each update and does not describe repayment within a loan cycle; fixed matching within cycles and borrower networks could show how within-group interactions shape repayment paths.

\section*{Data Availability}
We use the public replication materials of Sabin et al. \cite{sabin2026}, available on the Open Science Framework at \url{https://doi.org/10.17605/OSF.IO/26BFC}.

%=====================================================================

%=====================================================================

\end{document}